\documentclass[11pt,a4paper]{article}
\usepackage[T1]{fontenc}
\usepackage[utf8]{inputenc}
\usepackage{lmodern,microtype}
\usepackage[margin=26mm,top=24mm,bottom=26mm]{geometry}
\usepackage{amsmath,amssymb,amsthm,mathtools,booktabs,enumitem}
\usepackage{xcolor,tikz}
\usetikzlibrary{arrows.meta,positioning,fit,calc}
\definecolor{ink}{HTML}{123D5A}
\definecolor{sea}{HTML}{096A69}
\definecolor{copper}{HTML}{B75222}
\definecolor{softink}{HTML}{EBF2F7}
\definecolor{softsea}{HTML}{E9F4F4}
\definecolor{softcop}{HTML}{FBF0EB}
\usepackage[colorlinks=true,linkcolor=ink,citecolor=sea,urlcolor=sea]{hyperref}
\hypersetup{
  pdftitle={On the quantum complexity of free fermions in disguise},
  pdfauthor={Balazs Pozsgay},
  pdfsubject={Free fermions in disguise, frustration graphs, graph-Clifford algebras, Majorana rotations, quantum circuits}
}

\newtheorem{theorem}{Theorem}[section]
\newtheorem{lemma}[theorem]{Lemma}

\theoremstyle{remark}

\newcommand{\ii}{\mathrm{i}}
\newcommand{\id}{\mathbf{1}}

\newcommand{\SO}{\mathrm{SO}}

\newcommand{\ecf}{\mathrm{ECF}}
\newcommand{\arxiv}[1]{\href{https://arxiv.org/abs/#1}{arXiv:#1}}

\numberwithin{equation}{section}
\setlist{nosep,leftmargin=*}
\allowdisplaybreaks[2]

\title{On the quantum complexity of free fermions in disguise}
\author{Bal\'azs Pozsgay\\[0.5em]
\small MTA-ELTE ``Momentum'' Integrable Quantum Dynamics Research Group,\\
\small ELTE E\"otv\"os Lor\'and University, Budapest, Hungary}
\date{}

\begin{document}
\maketitle

\begin{abstract}
Fendley's open \emph{free-fermions-in-disguise} (FFD) spin chain has an exact
free-fermion spectrum despite having no local Jordan--Wigner representation,
raising the question of whether the Hamiltonian can be diagonalized---and a
complete eigenbasis prepared---by a polynomial-size quantum circuit. Here we
construct an explicit, ancilla-free quantum circuit of $O(M^2)$ elementary
gates that diagonalizes the open FFD Hamiltonian of $M$ generators for
arbitrary real couplings across the full Hilbert space. On physical spin-$1/2$
chains, the circuit compiles into $O(M^2)$ two-qubit gates and reduces the
Hamiltonian, via a constant-depth local Clifford layer, to $\lceil M/3\rceil$
single-qubit $Z$ fields, leaving all remaining qubits as free spectator degrees
of freedom that exhibit the model's extensive degeneracy. This unitary
reduction provides a self-contained alternative solution of the open FFD model
and directly prepares a complete orthonormal basis of exact (generically
non-Gaussian) eigenstates.
\end{abstract}

\section{Introduction}\label{sec:intro}

Constructing an explicit unitary quantum circuit that diagonalizes a many-body
spin Hamiltonian across its entire Hilbert space is one of the strongest forms
of quantum solvability. Once such a diagonalizing circuit is known,
initializing the computational basis states and running the inverse circuit
prepares a complete orthonormal basis of exact energy eigenstates---ground
states and finite-energy-density excited states alike. Moreover, sandwiching a
single layer of commuting phase rotations between the forward and inverse
circuits yields exact, Trotter-free real-time evolution at arbitrary evolution
times $t$ in a circuit depth independent of $t$. For
generic local spin Hamiltonians, however, exact diagonalization and
full-spectrum eigenstate preparation require exponentially many quantum gates.
Even for Yang--Baxter integrable interacting spin chains, where recent
Bethe-ansatz circuit constructions prepare eigenstates deterministically
without ancillas~\cite{Sopena22,Ruiz24}, the required multi-qubit gates grow
exponentially at finite excitation density and must be recompiled separately
for each target eigenstate (with polynomial-size full-spectrum circuits
achieved so far only in special fragmented models such as the folded XXZ
chain~\cite{Ruiz25Folded}).

The canonical exceptions with polynomial diagonalization complexity are spin
models reducible via the Jordan--Wigner transformation to quadratic
Hamiltonians in Majorana fermions, such as the open
transverse-field Ising and XY chains (and, more generally, models
whose anticommutation relations form the line graph of an acyclic root
graph~\cite{CF}). Because any quadratic
Majorana Hamiltonian is diagonalized by a global orthogonal rotation of the
fermionic modes, a single ancilla-free circuit of $O(M^2)$ local two-qubit
gates---implemented through matchgate or Givens-rotation
networks~\cite{VCL09,Ferris14,Kivlichan18,Jiang18}---reduces the entire
Hamiltonian to non-interacting single-qubit fields. Every eigenstate
produced in this way is a fermionic Gaussian state, and the resulting circuits
lie inside the classically simulatable matchgate group~\cite{TD02,JM08}.

A striking intermediate class of models was uncovered by
Fendley~\cite{Fendley}, who introduced an open three-spin chain whose spectrum
is exactly that of non-interacting fermions despite the absence of any local
Jordan--Wigner mapping. Subsequent work generalized this
\emph{free-fermions-in-disguise} (FFD) phenomenon to longer-range
chains~\cite{AP,AP2} and characterized it graph-theoretically through
claw-free, even-hole-free frustration graphs~\cite{ECF,CEM}, while revealing
rich algebraic, Hilbert-space, and dynamical
structures~\cite{FendleyPozsgay,FukaiPozsgayI,VP,FPV,SC,REM}. Unlike
conventional free-fermion chains, the open FFD model has generically
non-Gaussian eigenstates, an extensive level degeneracy governed by auxiliary
fermionic symmetries~\cite{Fendley,VP}, and non-bilinear local terms whose
commutators generate exponentially many operator products under generic local
unitaries. This poses a sharp physical question: \emph{does the hidden
free-fermion spectrum of the open FFD chain imply polynomial quantum circuit
complexity---in particular, can the full Hamiltonian be diagonalized explicitly
by a single polynomial-size, ancilla-free quantum circuit, and how does that
circuit act on the degenerate symmetry sector?}

In this paper we answer the complexity question affirmatively for Fendley's
open FFD chain with arbitrary real couplings and determine the circuit's exact
action on the degenerate symmetry sector. We construct an explicit,
representation-independent diagonalizing circuit of $O(M^2)$ elementary unitary
rotations that avoids exponential operator growth throughout the entire
evolution. This construction yields a self-contained
alternative solution of the open FFD model itself.

Mapped onto physical spin-$1/2$ chains, our circuit compiles without
ancillas into $O(M^2)$ two-qubit gates and reduces the Hamiltonian, via a
constant-depth local Clifford layer, to single-qubit $Z$ fields---preparing a
complete orthonormal eigenbasis, yielding exact real-time evolution in circuit
depth independent of the evolution time $t$, and isolating all remaining qubits
as free spectator degrees of freedom that account for the model's extensive
degeneracy. We further show that, for nonzero couplings, the same first
stage of the circuit simultaneously decouples the conserved
auxiliary symmetry charges of Refs.~\cite{Fendley,VP} (recalled in
Section~\ref{sec:aux}), enabling joint diagonalization of the Hamiltonian
and the nonlocal bilinear auxiliary charge within the same elementary gate
family. In Section~\ref{sec:problem} we
formalize the problem in a general frustration-graph algebra setting and
summarize the main results; the circuit is derived in Sections~\ref{sec:ffd}
and~\ref{sec:ffd_xview}, compiled onto spin chains in
Section~\ref{sec:ffd_phys}, extended to the auxiliary symmetry sector in
Section~\ref{sec:aux}, and discussed in Section~\ref{sec:discussion} (with
technical details in Appendices~\ref{sec:small_M}--\ref{sec:aux_proof}).

\section*{Notes and acknowledgments}

\paragraph{Note on AI tools.}
The underlying research question---whether the open FFD Hamiltonian can be
brought into Jordan--Wigner form by local unitary transformations---was
formulated by the human author, who gratefully acknowledges earlier discussions
with Samuel J.~Elman on this problem. The central idea for solving this
problem---identifying the explicit similarity transformations that achieve the
reduction---came from ChatGPT~6.3~Astra, which also carried out all theoretical
calculations in this work. The human author understood this construction,
recognized in particular that it prepares a complete basis of exact eigenstates
and constitutes an independent solution of the open FFD model, and subsequently
engaged in extensive follow-up discussions with the AI to develop the
manuscript into its present form. Gemini~4~Neon in Antigravity was used in
preparing the final version of the text.

\paragraph{Acknowledgments.}
This work was supported by the National Research, Development and Innovation
Office (NKFIH, Hungary) under Grants K-145904 and
2026-4.1.1-MISSZI\'OK-2026-00005.

\section{Problem statement and main results}\label{sec:problem}

Consider a finite simple graph $G=(V,E)$ with $M=|V|$ vertices. We attach to
each vertex $v\in V$ an abstract Hermitian involution $h_v$ and require that
two generators anticommute if and only if they are joined by an edge of $G$:
\begin{equation}\label{eq:graphclifford}
 h_v^\dagger = h_v,\qquad h_v^2 = \id,\qquad
 h_v h_w = (-1)^{[vw\in E]} h_w h_v .
\end{equation}
We refer to the associative $*$-algebra $\mathcal{A}(G)$ generated by
$\{h_v\}_{v\in V}$ subject only to~\eqref{eq:graphclifford} as the
\emph{frustration-graph algebra} (or \emph{graph-Clifford algebra}~\cite{Khovanova}) of
$G$, and to $G$ as the \emph{frustration graph}. Fixing an arbitrary total
order on $V$, the $2^M$ ordered square-free words
$h_I = \prod_{v\in I} h_v$ ($I\subseteq V$) form a linear basis of
$\mathcal{A}(G)$, with twisted multiplication on binary subsets $I\in\mathbb{F}_2^M$.
Given real coupling constants $b_v\in\mathbb{R}$, we study the Hamiltonian
\begin{equation}\label{eq:Hgeneral}
 H = \sum_{v\in V} b_v h_v .
\end{equation}
All identities derived in $\mathcal{A}(G)$ are completely
representation-independent: they hold identically in every concrete spin or
fermionic representation of~\eqref{eq:graphclifford}, even when the
representation imposes additional algebraic relations among the words $h_I$.

The overarching question behind this work is an algebraic and
circuit-complexity problem: \emph{for which frustration graphs $G$ can we
explicitly diagonalize $H$ in~\eqref{eq:Hgeneral}---for every choice of real
weights $b_v$---by a unitary similarity transformation $H\mapsto U H U^\dagger$
built inside $\mathcal{A}(G)$ into a linear combination of pairwise commuting
involutory words, how many elementary gates does $U$ require, and how does the
same circuit act on the remaining symmetry operators inside degenerate
multiplets?} In this paper we resolve these questions completely for Fendley's
open free-fermions-in-disguise (FFD) chain---our primary non-line-graph
model, introduced concretely below and in Section~\ref{sec:ffd}---while
deferring the general-graph classification across all even-hole-free claw-free
($\ecf$) frustration graphs to a companion paper~\cite{Companion}.

This question sits directly within the framework of hidden free-fermion spin
models. For a line graph $G=L(R)$ of an acyclic root graph $R$,
Chapman and Flammia~\cite{CF} showed that the generators $h_v$ admit a
termwise Jordan--Wigner representation as quadratic Majorana bilinears;
diagonalizing $H$ then reduces to a global orthogonal rotation of the
Majoranas.\footnote{The framework of~\cite{CF} is more general and
also covers root graphs containing cycles; we do not treat that general case
here, aside from the small chains $M=4,5$ analyzed explicitly in
Appendix~\ref{sec:small_M}.} Beyond line graphs, Fendley discovered an open three-spin chain whose
frustration graph is the squared path $G=P_M^2$ (the $M$-vertex graph with an
edge between $j$ and $k$ whenever $1\le |j-k|\le 2$, studied in detail in
Section~\ref{sec:ffd}), which is not a line graph for $M\ge 6$ yet still
possesses an exact free-fermion spectrum~\cite{Fendley}; Alcaraz and Pimenta
generalized this to arbitrary anticommutation range $p\ge 2$ ($G=P_M^p$, with
edges for $1\le |j-k|\le p$)~\cite{AP,AP2}.
Elman, Chapman, and Flammia~\cite{ECF} proved that the hidden free-fermion
spectrum extends to every frustration graph containing neither an induced
\emph{claw} ($K_{1,3}$, the four-vertex star consisting of one vertex adjacent
to three mutually nonadjacent vertices) nor an induced \emph{even hole} (an
induced cycle $C_{2m}$ of length $2m\ge 4$), a graph class we call
\emph{even-hole-free claw-free} ($\ecf$); see also~\cite{CEM} for sectorwise
free-fermion solutions beyond $\ecf$, and
\cite{FendleyPozsgay,FukaiPozsgayI,VP,FPV,SC,REM} for algebraic,
Hilbert-space, Krylov, and circuit studies of these models.

To state the spectral target precisely, let $\alpha(G)$ denote the
\emph{independence number} of $G$, namely the maximum size of an independent
set of vertices (equivalently, the largest number of pairwise commuting
generators among $\{h_v\}_{v\in V}$). The main theorem of Elman, Chapman, and
Flammia~\cite{ECF} (see also~\cite{FukaiPozsgayI,FPV}) establishes that for
every $\ecf$ frustration graph $G$ with real nonzero couplings $b_v$, there
exist $\alpha(G)$ canonical fermionic creation and annihilation operators
$\Psi_k^\dagger, \Psi_k$ ($k=1,\ldots,\alpha(G)$), acting on an
appropriate boundary extension of $\mathcal{A}(G)$ (or any faithful
representation supporting it),
which obey the canonical anticommutation relations
\begin{equation}\label{eq:car}
 \{\Psi_k, \Psi_\ell^\dagger\} = \delta_{k\ell}\,\id,\qquad
 \{\Psi_k, \Psi_\ell\} = \{\Psi_k^\dagger, \Psi_\ell^\dagger\} = 0 .
\end{equation}
From these fermionic modes one forms the $\alpha(G)$ Hermitian mode operators
\begin{equation}\label{eq:curlyZ}
 \mathcal{Z}_k = [\Psi_k^\dagger, \Psi_k] = 2\Psi_k^\dagger\Psi_k - \id,
 \qquad \mathcal{Z}_k^\dagger = \mathcal{Z}_k,\qquad \mathcal{Z}_k^2 = \id,
 \qquad [\mathcal{Z}_k, \mathcal{Z}_\ell] = 0 .
\end{equation}
The operators $\mathcal{Z}_k$ have mutually independent eigenvalues $\pm 1$,
and the Hamiltonian takes the diagonal free-fermion form
\begin{equation}\label{eq:Hdiag_Z}
 H = \sum_{k=1}^{\alpha(G)} \varepsilon_k\,\mathcal{Z}_k,
\end{equation}
so that the fermionic modes satisfy the raising and lowering commutation
relations
\begin{equation}\label{eq:H_Psi_comm}
 [H,\Psi_k^\dagger] = 2\varepsilon_k\,\Psi_k^\dagger,\qquad
 [H,\Psi_k] = -2\varepsilon_k\,\Psi_k .
\end{equation}
Without proving it here, we note that the positive single-particle energies
$\varepsilon_k$ are determined by the roots of the weighted
independence polynomial of the frustration graph $G$~\cite{ECF}.

Equation~\eqref{eq:Hdiag_Z} reveals the free-fermion spectrum, yet in the
original basis of $\mathcal{A}(G)$ the mode operators $\mathcal{Z}_k$ are
complicated nonlocal sums of words of arbitrarily high degree. Our goal is to
construct an explicit, representation-independent, polynomial-size unitary
$U$ inside $\mathcal{A}(G)$ that brings $H$ to the word-diagonal form
\begin{equation}\label{eq:Htarget}
 H_{\rm diag} := U H U^\dagger = \sum_{k=1}^{\alpha(G)} e_k\, B_k,
\end{equation}
where $B_1,\ldots,B_{\alpha(G)}\in\mathcal{A}(G)$ are pairwise commuting odd
Hermitian involutory words with independent binary
labels,\footnote{Independent binary labels ensure mutually
independent $\pm 1$ eigenvalues in $\mathcal{A}(G)$ and in any faithful
Pauli-string representation. In a quotient representation that fixes central
words, however, the signs can become constrained. For example, restricting to a
single $h_1 h_4$ eigensector at $M=4$ (Appendix~\ref{sec:small_M}) fixes the
product of the two mode signs.} and
the magnitudes $\{|e_1|,\ldots,|e_{\alpha(G)}|\}$ coincide (as a multiset) with
$\{\varepsilon_1,\ldots,\varepsilon_{\alpha(G)}\}$ (allowing some $e_k=0$
when couplings vanish). Conjugating~\eqref{eq:Htarget} back by $U^\dagger$
gives $H = \sum_{k=1}^{\alpha(G)} e_k\,(U^\dagger B_k U)$, so the conjugated
words $\operatorname{sgn}(e_k)\,U^\dagger B_k U$ furnish an explicit
realization of the free-fermion decomposition~\eqref{eq:Hdiag_Z} purely
inside $\mathcal{A}(G)$.\footnote{For simplicity we assume here
that there are no zero-energy modes ($e_k\ne 0$).} We refrain from identifying $U\mathcal{Z}_k U^\dagger$
term by term with $B_k$ in general: the circuit fixes the mode ordering and
signs of $e_k$ only up to permutations and sign flips, and whenever $H$
possesses spectral degeneracies (either repeated single-particle energies
$\varepsilon_j=\varepsilon_k$ or accidental many-body degeneracies among
sums $\sum_k \pm\varepsilon_k$), the operators $\mathcal{Z}_k$ in
\eqref{eq:Hdiag_Z} are themselves not uniquely determined by $H$ alone. For
generic real couplings without spectral degeneracies, the unordered set
$\{\operatorname{sgn}(e_k)\,U^\dagger B_k U\}$ agrees with $\{\mathcal{Z}_k\}$.

\paragraph{Gate set and elementary rotations.}
The most elementary unitaries generated by individual terms of~\eqref{eq:Hgeneral}
are the \emph{single-generator rotations}
\begin{equation}\label{eq:singlegate}
 U_v(\theta) = \exp(\ii\theta h_v) = \cos\theta\,\id + \ii\sin\theta\,h_v,
 \qquad v\in V,\qquad \theta\in\mathbb{R} .
\end{equation}
For every adjacent pair $uv\in E$, the product $h_u h_v$ satisfies
$(h_u h_v)^\dagger = -h_u h_v$ and $(h_u h_v)^2 = -\id$, generating the
two-letter \emph{edge-product rotation}
\begin{equation}\label{eq:edgegate}
 R_{uv}(\theta) = \exp\!\left(\frac{\theta}{2}\, h_u h_v\right)
 = \cos\!\left(\frac{\theta}{2}\right)\id + \sin\!\left(\frac{\theta}{2}\right) h_u h_v .
\end{equation}
Under conjugation $H\mapsto U H U^\dagger$ (with the rightmost factor of $U$
applied first), $R_{uv}(\theta)$ acts on any word $B\in\mathcal{A}(G)$ by the
exact rule
\begin{equation}\label{eq:basicconj}
 R_{uv}(\theta)\, B\, R_{uv}(\theta)^\dagger =
 \begin{cases}
  B, & [h_u h_v, B]=0,\\[2pt]
  (\cos\theta)\,B + (\sin\theta)\,(h_u h_v) B, & \{h_u h_v, B\}=0 ,
 \end{cases}
\end{equation}
preserving both word-degree parity and Hermiticity. Using $\{h_u, h_v\} = 0$,
the quarter turn $U_u(\pi/4)$ maps $h_v \mapsto \ii h_u h_v$, so every
edge-product rotation factors into three single-generator rotations:
\begin{equation}\label{eq:edge_factor}
 R_{uv}(\theta)
 = U_u\!\left(\frac{\pi}{4}\right)\,
   U_v\!\left(-\frac{\theta}{2}\right)\,
   U_u\!\left(-\frac{\pi}{4}\right) .
\end{equation}
Every diagonalizing unitary $U$ constructed in this paper is an ancilla-free
product of edge-product rotations~\eqref{eq:edgegate} inside $\mathcal{A}(G)$
(with coupling-dependent real angles $\theta$). Because each $R_{uv}(\theta)$
rotates \emph{all} words anticommuting with $h_u h_v$ simultaneously, the main
challenge is to control these external rotations.

\paragraph{Polynomial versus exponential operator growth.}
This clarifies why line graphs are simple while non-line graphs are
not. When $G=L(R)$ is the line graph of an acyclic root graph $R$
on $N$ vertices (with $N = M+1$ when $R$ is connected, and
$N\le 2M$ in general after discarding isolated vertices), the generators admit
a faithful Majorana bilinear representation~\cite{CF},
\begin{equation}\label{eq:maj_bilinear}
 h_v = \ii\gamma_{a(v)}\gamma_{b(v)},\qquad
 \{\gamma_a,\gamma_b\} = 2\delta_{ab}\,\id,\qquad
 \gamma_a^\dagger = \gamma_a ,
\end{equation}
where $a(v)b(v)$ is the edge of $R$ labelled by $v\in V$. Every
single-generator rotation
$U_v(\theta) = \exp(-\theta\gamma_{a(v)}\gamma_{b(v)})$ and every adjacent
edge-product rotation
$R_{uv}(\theta) = \exp(-\tfrac{\theta}{2}\gamma_a\gamma_c)$ (for edges $ab$
and $bc$ sharing endpoint $b$) then induces an $\SO(N)$ orthogonal rotation of
the Majorana modes $\gamma_a$ by conjugation, so \emph{any} sequence of such
gates keeps $H$ inside a subspace of Majorana bilinears of dimension at most
$\binom{N}{2}=O(M^2)$.

Beyond line graphs---already on Fendley's open
chain $P_M^2$ for $M\ge 6$---no such polynomial-dimensional closure holds:
unrestricted sequences of $U_v(\theta)$ or $R_{uv}(\theta)$---even
linear-length sequences from the same gate family~\cite{Companion}---can
generate exponentially many operator words in the $2^M$-dimensional algebra.
Diagonalizing $H$ efficiently by elementary rotations therefore requires
carefully coordinating the gate order and rotation angles so that intermediate
higher-degree words remain controlled and ultimately cancel.

\paragraph{Spin representations, eigenstate preparation, and real-time evolution.}
In any faithful Pauli-string realization of~\eqref{eq:graphclifford} on $n$
spin-$1/2$ qubits, every word in $\mathcal{A}(G)$ is a Pauli string (up to
phase). Each gate~\eqref{eq:edgegate} then becomes a multi-qubit Pauli
rotation, and the commuting output words $B_1,\ldots,B_{\alpha(G)}$
in~\eqref{eq:Htarget} form independent generators of an abelian stabilizer
group. Consequently, a Clifford unitary $\mathcal{C}$ maps them simultaneously onto
single-qubit Pauli-$Z$ operators $Z_{q_1},\ldots,Z_{q_{\alpha(G)}}$ supported
on a subset $\{q_1,\ldots,q_{\alpha(G)}\}\subseteq\{1,\ldots,n\}$ of
$\alpha(G)\le n$ qubits,
$\mathcal{C} U H U^\dagger \mathcal{C}^\dagger = \sum_{k=1}^{\alpha(G)} e_k Z_{q_k}$; for the open
FFD chain we construct $\mathcal{C}$ explicitly in constant depth~$3$ in
Section~\ref{sec:ffd_phys}, exposing the remaining $n-\alpha(G)$
qubits as free spectator degrees of freedom. Every computational basis bit
string $|\boldsymbol{\sigma}\rangle = |\sigma_1\cdots\sigma_n\rangle$
($\sigma_j\in\{0,1\}$) is then an exact eigenstate of
$\mathcal{C} U H U^\dagger \mathcal{C}^\dagger$ whose energy depends only on the active subset of
bits $\{\sigma_{q_1},\ldots,\sigma_{q_{\alpha(G)}}\}$, while the remaining
$n-\alpha(G)$ bits do not enter the energy and label the degenerate spectator
states. Running the inverse circuit prepares a complete orthonormal eigenbasis
without recompilation per state,
\begin{equation}\label{eq:eigenstate_prep}
 |\psi_{\boldsymbol{\sigma}}\rangle = U^\dagger \mathcal{C}^\dagger |\boldsymbol{\sigma}\rangle,
 \qquad H|\psi_{\boldsymbol{\sigma}}\rangle = E(\boldsymbol{\sigma})\,|\psi_{\boldsymbol{\sigma}}\rangle,
 \qquad E(\boldsymbol{\sigma}) = \sum_{k=1}^{\alpha(G)} (-1)^{\sigma_{q_k}} e_k .
\end{equation}
Similarly, within the continuous-angle Pauli-rotation gate model, sandwiching a
single layer of $\alpha(G)$ parallel single-qubit $Z$-rotations implements
exact, Trotter-free real-time evolution at arbitrary time $t\in\mathbb{R}$ in a
circuit depth independent of $t$:
\begin{equation}\label{eq:time_evol}
 e^{-\ii t H}
 = U^\dagger \left(\prod_{k=1}^{\alpha(G)} \exp\!\big(-\ii t e_k B_k\big)\right) U
 = U^\dagger \mathcal{C}^\dagger \left(\prod_{k=1}^{\alpha(G)} \exp\!\big(-\ii t e_k Z_{q_k}\big)\right) \mathcal{C} U .
\end{equation}

\paragraph{Main results for Fendley's open FFD chain.}
Having fixed the general framework, we focus for the remainder of this paper on
Fendley's open FFD chain $G = P_M^2$ with arbitrary real couplings
$b_1,\ldots,b_M$ and independence number $\alpha(P_M^2) = S = \lceil M/3\rceil$.

\smallskip
\noindent Our main results are as follows:
\begin{enumerate}[label=\arabic*.,itemsep=4pt,topsep=6pt]
 \item \emph{Single-family $O(M^2)$ algebraic diagonalization (Sections~\ref{sec:ffd} and~\ref{sec:ffd_xview}).}
 Using only the adjacent edge-product gates
 $R_j(\theta) = \exp(\tfrac{\theta}{2} h_j h_{j+1})$ inside $\mathcal{A}(P_M^2)$,
 we construct an explicit two-stage circuit of $O(M^2)$ gates reducing $H$ to
 $S=\lceil M/3\rceil$ pairwise commuting original generators (see~\eqref{eq:ffd_final} below):
 Stage~1 maps $H$ into Jordan--Wigner path form while keeping the intermediate
 operator support linear in $M$ (Theorem~\ref{thm:ffd_sweep}), and Stage~2
 completes the diagonalization using the same gate family. In
 particular, this provides an independent, constructive proof of the model's
 free-fermion spectrum and a direct $O(M^2)$ algebraic reduction of its
 single-particle energies to a bidiagonal singular-value problem. We derive
 Stage~1 first directly in the word basis (Section~\ref{sec:ffd}) and then via
 Fendley's supersymmetry-type root generators, which explains the linear
 operator bound structurally (Section~\ref{sec:ffd_xview}).

 \item \emph{Spin-chain compilation and reduction to $Z$ fields
 (Section~\ref{sec:ffd_phys} and Appendix~\ref{sec:ffd_phys_gates}).}
 In the standard spin-$1/2$ realizations of the open FFD chain, the circuit
 compiles without ancillas into $O(M^2)$ two-qubit gates, and a
 constant-depth-$3$ local Clifford layer maps the commuting output to $S$
 single-qubit $Z$ fields. This directly realizes~\eqref{eq:eigenstate_prep}--\eqref{eq:time_evol}
 and exposes all remaining qubits as free spectators accounting for the
 extensive degeneracy.

 \item \emph{Simultaneous diagonalization of the degeneracy-resolving symmetry
 sector (Section~\ref{sec:aux}).}
 For nonzero real couplings, we connect our construction to the nonlocal
 conserved symmetry charges previously introduced to resolve the extensive
 degeneracies of the open FFD chain~\cite{Fendley,VP}. We prove that the exact
 same Stage~1 circuit simultaneously reduces both $H$ and a
 nonlocal bilinear auxiliary charge
 to two mutually commuting Jordan--Wigner paths
 (Theorem~\ref{thm:aux_paths}), so that appending commuting Stage~2 rotations
 from the same gate family $R_j(\theta)$ diagonalizes the
 Hamiltonian and this auxiliary charge simultaneously in $O(M^2)$ gates
 (Theorem~\ref{thm:aux_diagonal}).
\end{enumerate}

We conclude in Section~\ref{sec:discussion} with a discussion of open problems
and an outlook on extending these constructions to general $\ecf$ frustration
graphs.

\section{Exact algebraic diagonalization of the open FFD chain}\label{sec:ffd}

We now work out Fendley's open free-fermions-in-disguise (FFD)
chain~\cite{Fendley} in complete detail and in a purely algebraic,
representation-independent manner inside the graph-Clifford word basis of
$\mathcal{A}(P_M^2)$. Subsection~\ref{sec:ffd_arch} fixes the algebra, outlines
our two-stage diagonalization strategy at a high level, and introduces the
elementary edge-product gates $R_j(\theta)$ together with the three-letter
words they create. Subsection~\ref{sec:ffd_examples} then develops Stage~1
(reduction to Jordan--Wigner path form) concretely on $M=5$---including a
step-by-step operator diagram---and outlines how two successive sweeps
decouple on $M=8$. Equipped with this intuition,
Subsection~\ref{sec:ffd_wordview} formalizes the general Stage~1 recursion and
proves the single-sweep theorem directly in the word basis,
Subsection~\ref{sec:ffd_stage2} carries out Stage~2 (diagonalizing the
resulting Jordan--Wigner path using the same elementary gates), and
Subsection~\ref{sec:ffd_transfer} connects our circuit directly to Fendley's
transfer matrix and transfer polynomial. An alternative derivation of Stage~1
using Fendley's supersymmetry-type root generators $x_i$ follows in
Section~\ref{sec:ffd_xview}.

\subsection{The open FFD algebra, two-stage strategy, and elementary gates}\label{sec:ffd_arch}

The open FFD frustration graph is the square of the $M$-vertex path,
$G = P_M^2$. Its frustration-graph algebra $\mathcal{A}(P_M^2)$ is generated by $M$
Hermitian involutions $h_1,\ldots,h_M$ obeying
\begin{equation}\label{eq:ffd_alg}
 h_j^\dagger = h_j,\qquad h_j^2 = \id,\qquad
 h_j h_k = \begin{cases}
  -h_k h_j, & 1\le |j-k|\le 2,\\[2pt]
  +h_k h_j, & |j-k|\ge 3,
 \end{cases}
\end{equation}
and the Hamiltonian with arbitrary real couplings is
\begin{equation}\label{eq:ffd_H}
 H = \sum_{j=1}^M b_j h_j,\qquad b_j\in\mathbb{R}.
\end{equation}
In Fendley's concrete spin-$1/2$ realization on $M+2$ qubits,
$h_j = Z_j Z_{j+1} X_{j+2}$ (which is faithful because each $h_j$ carries a
unique $X_{j+2}$ coordinate), but nothing in our algebraic derivation below
uses this spin representation.

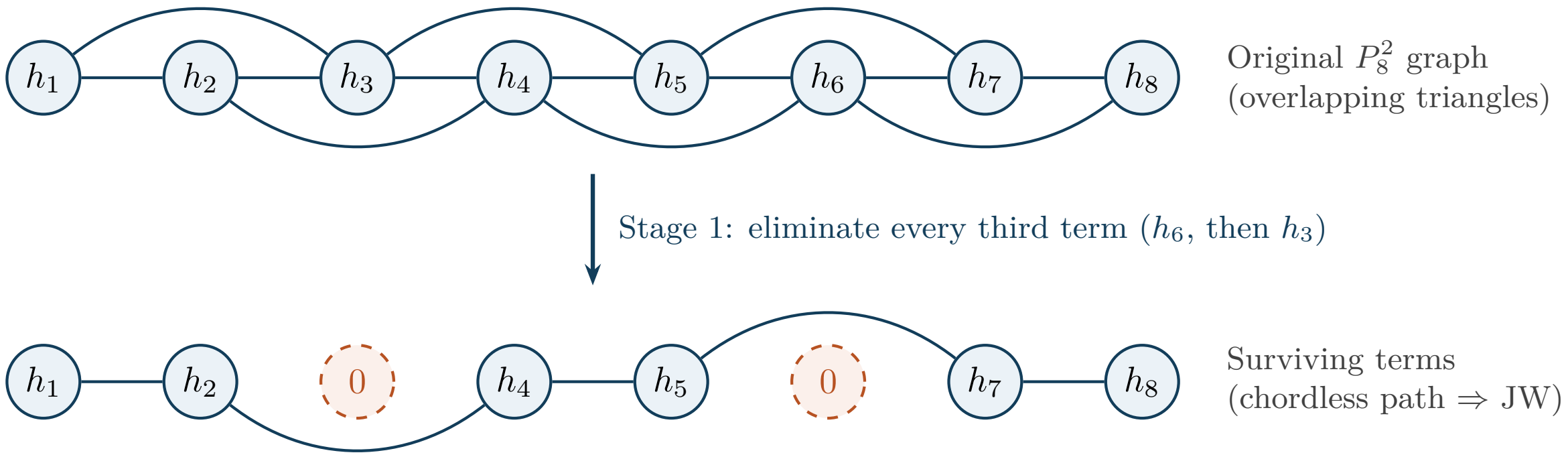
\begin{figure}[t]
\centering
\begin{tikzpicture}[
  font=\small,
  v/.style={circle,draw=ink,thick,fill=softink,minimum size=7.2mm,inner sep=1pt},
  vdel/.style={circle,draw=copper,thick,dashed,fill=softcop,minimum size=7.2mm,inner sep=1pt,text=copper},
  e/.style={thick,ink}
]
  \foreach \k in {1,...,8} {
    \node[v] (a\k) at ({(\k-1)*1.55}, 0) {$h_{\k}$};
  }
  \draw[e] (a1)--(a2)--(a3)--(a4)--(a5)--(a6)--(a7)--(a8);
  \draw[e] (a1) to[bend left=38] (a3);
  \draw[e] (a3) to[bend left=38] (a5);
  \draw[e] (a5) to[bend left=38] (a7);
  \draw[e] (a2) to[bend right=38] (a4);
  \draw[e] (a4) to[bend right=38] (a6);
  \draw[e] (a6) to[bend right=38] (a8);
  \node[anchor=west,font=\footnotesize,align=left,text=black!75] at (11.55, 0)
    {Original $P_8^2$ graph\\(overlapping triangles)};

  \draw[-{Stealth[length=6pt]},very thick,ink] (5.425, -0.95) --
    node[right=3pt,font=\footnotesize,text=ink,align=left]
      {Stage 1: eliminate every third term ($h_6$, then $h_3$)}
    (5.425, -2.05);

  \node[v]    (b1) at (0.00, -3.0) {$h_1$};
  \node[v]    (b2) at (1.55, -3.0) {$h_2$};
  \node[vdel] (b3) at (3.10, -3.0) {$0$};
  \node[v]    (b4) at (4.65, -3.0) {$h_4$};
  \node[v]    (b5) at (6.20, -3.0) {$h_5$};
  \node[vdel] (b6) at (7.75, -3.0) {$0$};
  \node[v]    (b7) at (9.30, -3.0) {$h_7$};
  \node[v]    (b8) at (10.85, -3.0) {$h_8$};
  \draw[e] (b1)--(b2);
  \draw[e] (b2) to[bend right=38] (b4);
  \draw[e] (b4)--(b5);
  \draw[e] (b5) to[bend left=38] (b7);
  \draw[e] (b7)--(b8);
  \node[anchor=west,font=\footnotesize,align=left,text=black!75] at (11.55, -3.0)
    {Surviving terms\\(chordless path $\Rightarrow$ JW)};
\end{tikzpicture}
\caption{Effect of Stage~1 on the frustration graph of the open FFD chain,
illustrated for $M=8$. Vertices represent the generators $h_j$ and edges join
anticommuting pairs (distances $1$ and $2$ in $P_M^2$). Eliminating every
third coefficient ($b'_6 = b'_3 = 0$) removes all triangles and leaves a
chordless path on the surviving terms $h_1, h_2, h_4, h_5, h_7, h_8$, which
obey the exchange algebra of a nearest-neighbour Jordan--Wigner chain.}
\label{fig:ffd_frust_graph}
\end{figure}

\paragraph{High-level two-stage strategy.}
Before introducing specific gate schedules or formulas, let us state the
overall strategy. We diagonalize~\eqref{eq:ffd_H} inside $\mathcal{A}(P_M^2)$
in two distinct stages:
\begin{enumerate}[label=\arabic*.,itemsep=3pt]
 \item \emph{Stage 1 (Reduction to Jordan--Wigner path form).}
 If every third term in~\eqref{eq:ffd_H} were absent---for instance, if the
 coefficients of $h_{M-2}, h_{M-5}, \ldots$ vanished---then the surviving
 generators would anticommute solely between consecutive surviving indices,
 reducing the frustration graph $P_M^2$ to a chordless path (the exchange
 algebra of a standard nearest-neighbour Jordan--Wigner chain; see
 Figure~\ref{fig:ffd_frust_graph}). Our goal in Stage~1 is to eliminate
 every third generator by a sequence of unitary rotations inside
 $\mathcal{A}(P_M^2)$. This is accomplished by a sequence of \emph{sweeps},
 one sweep per deleted generator. Crucially, during a sweep, intermediate
 higher-degree operator products are generated along the way; the
 sweep is engineered so that by the end of the sweep all extra operators
 cancel completely and the conjugated Hamiltonian returns strictly to the
 linear span of the original generators $\{h_1,\ldots,h_M\}$, with one
 additional coefficient set to zero.
 \item \emph{Stage 2 (Diagonalization of the Jordan--Wigner path).}
 Once Stage~1 has reduced $H$ to a path Hamiltonian, standard orthogonal
 Majorana rotations---synthesized from the same elementary gate
 family---diagonalize it into a linear combination of $\lceil M/3\rceil$
 pairwise commuting original generators.
\end{enumerate}

\paragraph{Elementary gates and external three-letter words.}
Every gate in both stages belongs to the single elementary edge-product family
\begin{equation}\label{eq:ffd_R}
 R_j(\theta) = \exp\!\left(\frac{\theta}{2}\, h_j h_{j+1}\right)
 = \cos\!\left(\frac{\theta}{2}\right)\id + \sin\!\left(\frac{\theta}{2}\right) h_j h_{j+1},
 \qquad 1\le j\le M-1.
\end{equation}
Using~\eqref{eq:ffd_alg}, we read off which original generators
anticommute with the product $h_j h_{j+1}$: since $h_j$ anticommutes with
$h_{j-2},h_{j-1},h_{j+1},h_{j+2}$ and $h_{j+1}$ anticommutes with
$h_{j-1},h_j,h_{j+2},h_{j+3}$, the symmetric difference leaves exactly four
anticommuting indices,
\begin{equation}\label{eq:ffd_four}
 \{h_j h_{j+1}, h_k\} = 0 \iff k \in \{j-2,\, j,\, j+1,\, j+3\}\cap\{1,\ldots,M\}.
\end{equation}
Every other $h_k$ commutes with $h_j h_{j+1}$ and is untouched by $R_j(\theta)$.
On the two internal terms $h_j, h_{j+1}$ we have $(h_j h_{j+1}) h_j = -h_{j+1}$
and $(h_j h_{j+1}) h_{j+1} = h_j$, so $R_j(\theta)$ performs an ordinary planar
rotation of $(h_j, h_{j+1})$:
\begin{equation}\label{eq:ffd_pairrot}
 R_j(\theta)\,(a h_j + d h_{j+1})\,R_j(\theta)^\dagger
 = (a\cos\theta + d\sin\theta)\,h_j + (d\cos\theta - a\sin\theta)\,h_{j+1}.
\end{equation}
What makes the FFD problem nontrivial is the presence of the two \emph{external}
anticommuting neighbours $h_{j-2}$ and $h_{j+3}$ in~\eqref{eq:ffd_four}.
By~\eqref{eq:basicconj}, conjugating $h_{j-2}$ and $h_{j+3}$ by $R_j(\theta)$
creates two three-letter words:
\begin{align}
 R_j(\theta)\, h_{j-2}\, R_j(\theta)^\dagger
 &= \cos\theta\, h_{j-2} + \sin\theta\, (h_j h_{j+1}) h_{j-2}
  = \cos\theta\, h_{j-2} - \sin\theta\, h_{j-2} h_j h_{j+1}, \label{eq:ffd_ext_left}\\
 R_j(\theta)\, h_{j+3}\, R_j(\theta)^\dagger
 &= \cos\theta\, h_{j+3} + \sin\theta\, (h_j h_{j+1}) h_{j+3}
  = \cos\theta\, h_{j+3} + \sin\theta\, h_j h_{j+1} h_{j+3}, \label{eq:ffd_ext_right}
\end{align}
where the minus sign in~\eqref{eq:ffd_ext_left} comes from commuting $h_{j-2}$
past $h_{j+1}$ and anticommuting it past $h_j$. Thus a bulk gate
$R_j(\theta)$ with $\sin\theta\ne 0$ generates such three-letter words whenever
$h_{j-2}$ or $h_{j+3}$ is present in $H$. Controlling these operators so that
they do not proliferate---and cancelling them completely by the end of each
sweep---is the heart of the construction.

\subsection{Worked examples of Stage 1: \texorpdfstring{$M=5$}{M=5} and \texorpdfstring{$M=8$}{M=8}}\label{sec:ffd_examples}

Before stating the general sweep theorem, we uncover the Stage~1 cancellation
mechanism concretely on small chains. Throughout this subsection we carry out
\emph{only} Stage~1---bringing $H$ into Jordan--Wigner path form---and defer
the Stage~2 diagonalization of the resulting Jordan--Wigner path to
Subsection~\ref{sec:ffd_stage2}. For $M=2,3,4,5$, the frustration graph
$P_M^2$ is in fact still a line graph, so the generators $h_j$ admit a direct
Jordan--Wigner Majorana bilinear representation (collected for completeness in
Appendix~\ref{sec:small_M}), whereas genuine non-line-graph frustration begins
at $M=6$. Even though the $M=5$ chain can thus still be solved directly
within this quadratic Majorana framework, we nevertheless analyze
$M=5$ here using the general Stage~1 sweep method that extends to arbitrary $M$.

\paragraph{The $M=5$ chain.}
Consider $H = \sum_{j=1}^5 b_j h_j$ with arbitrary real couplings. Our
Stage~1 goal is to \emph{eliminate the middle term $h_3$} (setting $b'_3 = 0$)
while returning strictly to the span of $\{h_1, h_2, h_4, h_5\}$, whose
frustration graph is a four-vertex path.

How should we proceed using only the gates $R_j(\theta)$? The most direct
first attempt is to rotate $h_3$ out immediately by pairing it with $h_4$ and
applying $R_3(\theta)$: since~\eqref{eq:ffd_pairrot} performs a planar
rotation in the $(h_3, h_4)$ subspace, we can always choose an angle $\theta$
such that
\[
 R_3(\theta)\,(b_3 h_3 + b_4 h_4)\,R_3(\theta)^\dagger = b'_4 h_4 ,
\]
eliminating $h_3$ in a single step. By~\eqref{eq:ffd_four}, however,
$h_3 h_4$ commutes with $h_2$ and $h_5$ (and $h_6$ does not exist),
while its unique external anticommuting neighbour is $h_1$. For generic
couplings (with $b_1\sin\theta\ne 0$), applying $R_3(\theta)$ splits $b_1 h_1$
via~\eqref{eq:ffd_ext_left} into $h_1$ plus the three-letter word
\[
 T_1 := (h_3 h_4) h_1 = -h_1 h_3 h_4 .
\]
If we stopped after this single rotation, $h_3$ would vanish, but the extra
three-letter word $T_1$ would remain in the Hamiltonian. To eliminate $T_1$,
observe that a quarter turn $R_3(\pi/2)$ sends
$T_1 = (h_3 h_4) h_1 \mapsto (h_3 h_4)^2 h_1 = -h_1$, mapping the triple back
onto $h_1$. Two consequences follow from planning for this final
quarter turn $R_3(\pi/2)$:
\begin{itemize}[itemsep=2pt,topsep=5pt]
 \item \emph{Zero $h_4$ first, not $h_3$:} Because the final $R_3(\pi/2)$
 swaps $h_3 \mapsto -h_4$ and $h_4 \mapsto h_3$, we want $h_4$ to be absent
 (and $h_3$ to be present) just before the final $R_3(\pi/2)$ acts, so that
 $R_3(\pi/2)$ moves the surviving weight from $h_3$ onto $h_4$ and leaves
 $h_3$ empty. Hence our first gate $R_3(\theta_3)$ must rotate
 $b_3 h_3 + b_4 h_4 \mapsto -r_3 h_3$ (eliminating $h_4$).
 \item \emph{Clear $h_1$ before applying $R_3(\pi/2)$:} We cannot apply
 $R_3(\pi/2)$ immediately after $R_3(\theta_3)$, because $h_1$ is still present
 with coefficient $c_3 b_1$, and $R_3(\pi/2)$ would map that remaining $h_1$
 back into a new triple $T_1$. Before executing $R_3(\pi/2)$, we must
 therefore rotate all weight out of $h_1$ into $h_2$ using $R_1$.
 Crucially, by~\eqref{eq:ffd_four} at $j=1$, the generator $h_1 h_2$
 anticommutes precisely with $\{h_1, h_2, h_4\}$ and commutes with $h_3$ and
 $h_5$. In particular, $h_1 h_2$ anticommutes with two factors ($h_1$ and
 $h_4$) of $T_1 = -h_1 h_3 h_4$ and commutes with $h_3$, so $h_1 h_2$ commutes
 with $T_1$. Thus $R_1$ acts exclusively in the $(h_1, h_2)$ plane while
 leaving $T_1$, $h_3$, and $h_5$ invariant.
\end{itemize}

\begin{figure}[t]
\centering
\begin{tikzpicture}[
  x=1cm, y=1cm,
  font=\footnotesize,
  op/.style={draw=ink!75, fill=softink, rounded corners=2.5pt, minimum width=0.92cm, minimum height=0.52cm, inner sep=1pt, font=\footnotesize},
  trip/.style={draw=copper!85, fill=softcop, rounded corners=2.5pt, minimum width=0.92cm, minimum height=0.52cm, inner sep=1pt, font=\footnotesize\bfseries, text=copper},
  empty/.style={draw=black!22, dashed, rounded corners=2.5pt, minimum width=0.92cm, minimum height=0.52cm, inner sep=1pt, font=\scriptsize, text=black!35},
  gbox/.style={draw=ink, fill=softink, rounded corners=2.5pt, minimum width=1.65cm, minimum height=0.52cm, inner sep=2pt, font=\footnotesize},
  qbox/.style={draw=ink, fill=softink, rounded corners=2.5pt, minimum width=1.65cm, minimum height=0.52cm, inner sep=2pt, font=\footnotesize},
  spec/.style={-{Latex[length=1.7mm]}, draw=black!32, dashed, line width=0.55pt},
  dact/.style={-{Latex[length=2.1mm]}, draw=ink, line width=0.95pt},
  ract/.style={-{Latex[length=2.1mm]}, draw=ink, line width=0.95pt},
  tact/.style={-{Latex[length=2.1mm]}, draw=copper, line width=0.95pt, preaction={draw=white, line width=2.8pt}},
  note/.style={anchor=west, font=\scriptsize, text=black!72}
]

  \node[anchor=east, font=\scriptsize\bfseries, text=black!75] at (-0.85, 0.0) {Initial $H$};
  \node[empty] (r0c1) at (0.00, 0.0) {$0$};
  \node[op]    (r0c2) at (1.45, 0.0) {$h_1$};
  \node[op]    (r0c3) at (2.90, 0.0) {$h_2$};
  \node[op]    (r0c4) at (4.35, 0.0) {$h_3$};
  \node[op]    (r0c5) at (5.80, 0.0) {$h_4$};
  \node[op]    (r0c6) at (7.25, 0.0) {$h_5$};
  \node[note] at (8.05, 0.0) {target: eliminate $h_3$};

  \node[anchor=east, font=\scriptsize, text=black!65] at (-0.85, -1.7) {$H^{(1)}$};
  \node[trip]  (r1c1) at (0.00, -1.7) {$T_1$};
  \node[op]    (r1c2) at (1.45, -1.7) {$h_1$};
  \node[op]    (r1c3) at (2.90, -1.7) {$h_2$};
  \node[op]    (r1c4) at (4.35, -1.7) {$h_3$};
  \node[empty] (r1c5) at (5.80, -1.7) {$0$};
  \node[op]    (r1c6) at (7.25, -1.7) {$h_5$};

  \node[anchor=east, font=\scriptsize, text=black!65] at (-0.85, -3.4) {$H^{(2)}$};
  \node[trip]  (r2c1) at (0.00, -3.4) {$T_1$};
  \node[op]    (r2c2) at (1.45, -3.4) {$h_1$};
  \node[empty] (r2c3) at (2.90, -3.4) {$0$};
  \node[op]    (r2c4) at (4.35, -3.4) {$h_3$};
  \node[empty] (r2c5) at (5.80, -3.4) {$0$};
  \node[op]    (r2c6) at (7.25, -3.4) {$h_5$};

  \node[anchor=east, font=\scriptsize, text=black!65] at (-0.85, -5.1) {$H^{(3)}$};
  \node[trip]  (r3c1) at (0.00, -5.1) {$T_1$};
  \node[empty] (r3c2) at (1.45, -5.1) {$0$};
  \node[op]    (r3c3) at (2.90, -5.1) {$h_2$};
  \node[op]    (r3c4) at (4.35, -5.1) {$h_3$};
  \node[empty] (r3c5) at (5.80, -5.1) {$0$};
  \node[op]    (r3c6) at (7.25, -5.1) {$h_5$};

  \node[anchor=east, font=\scriptsize\bfseries, text=black!75] at (-0.85, -6.8) {$H_{\rm path}$};
  \node[empty] (r4c1) at (0.00, -6.8) {$0$};
  \node[op]    (r4c2) at (1.45, -6.8) {$h_1$};
  \node[op]    (r4c3) at (2.90, -6.8) {$h_2$};
  \node[empty] (r4c4) at (4.35, -6.8) {$0$};
  \node[op]    (r4c5) at (5.80, -6.8) {$h_4$};
  \node[op]    (r4c6) at (7.25, -6.8) {$h_5$};
  \node[note] at (8.05, -6.8) {path $(h_1,h_2,h_4,h_5)$};

  \node[gbox] at (-2.05, -0.85) {$R_3(\theta_3)$};
  \node[gbox] at (-2.05, -2.55) {$R_1(\theta_1)$};
  \node[qbox] at (-2.05, -4.25) {$R_1(\pi/2)$};
  \node[qbox] at (-2.05, -5.95) {$R_3(\pi/2)$};

  \node[note] at (8.05, -0.85) {fixes $h_2, h_5$};
  \node[note] at (8.05, -2.55) {fixes $T_1, h_3$};
  \node[note] at (8.05, -4.25) {fixes $T_1, h_3$};
  \node[note] at (8.05, -5.95) {fixes $h_2, h_5$};

  \draw[tact] (r0c2.south west) -- (r1c1.north east);
  \draw[dact] (r0c2.south) -- (r1c2.north);
  \draw[spec] (r0c3.south) -- (r1c3.north);
  \draw[dact] (r0c4.south) -- (r1c4.north);
  \draw[dact] (r0c5.south west) -- (r1c4.north east);
  \draw[spec] (r0c6.south) -- (r1c6.north);

  \draw[spec] (r1c1.south) -- (r2c1.north);
  \draw[dact] (r1c2.south) -- (r2c2.north);
  \draw[dact] (r1c3.south west) -- (r2c2.north east);
  \draw[spec] (r1c4.south) -- (r2c4.north);
  \draw[spec] (r1c6.south) -- (r2c6.north);

  \draw[spec] (r2c1.south) -- (r3c1.north);
  \draw[ract] (r2c2.south east) -- (r3c3.north west);
  \draw[spec] (r2c4.south) -- (r3c4.north);
  \draw[spec] (r2c6.south) -- (r3c6.north);

  \draw[tact] (r3c1.south east) -- (r4c2.north west);
  \draw[spec] (r3c3.south) -- (r4c3.north);
  \draw[ract] (r3c4.south east) -- (r4c5.north west);
  \draw[spec] (r3c6.south) -- (r4c6.north);
\end{tikzpicture}
\caption{Step-by-step operator evolution during Stage~1 for the $M=5$ open FFD
chain (eliminating $h_3$, where $T_1 = -h_1 h_3 h_4$). Each row lists
the operators present with nonzero coefficients after the gate shown on the
left; solid arrows track the active rotations (blue for rotations among the
original generators, and copper for the creation and annihilation of
$T_1$), while dashed gray arrows indicate spectator operators commuting with
the active gate. The right-hand margin lists the nearby and three-letter
operators left invariant by the active gate (omitting distant generators
outside its anticommutation neighbourhood). At the turning point, $R_1(\theta_1)$ and
$R_1(\pi/2)$ may be merged into the single gate $R_1(\theta_1+\pi/2)$.}
\label{fig:ffd_m5_flow}
\end{figure}
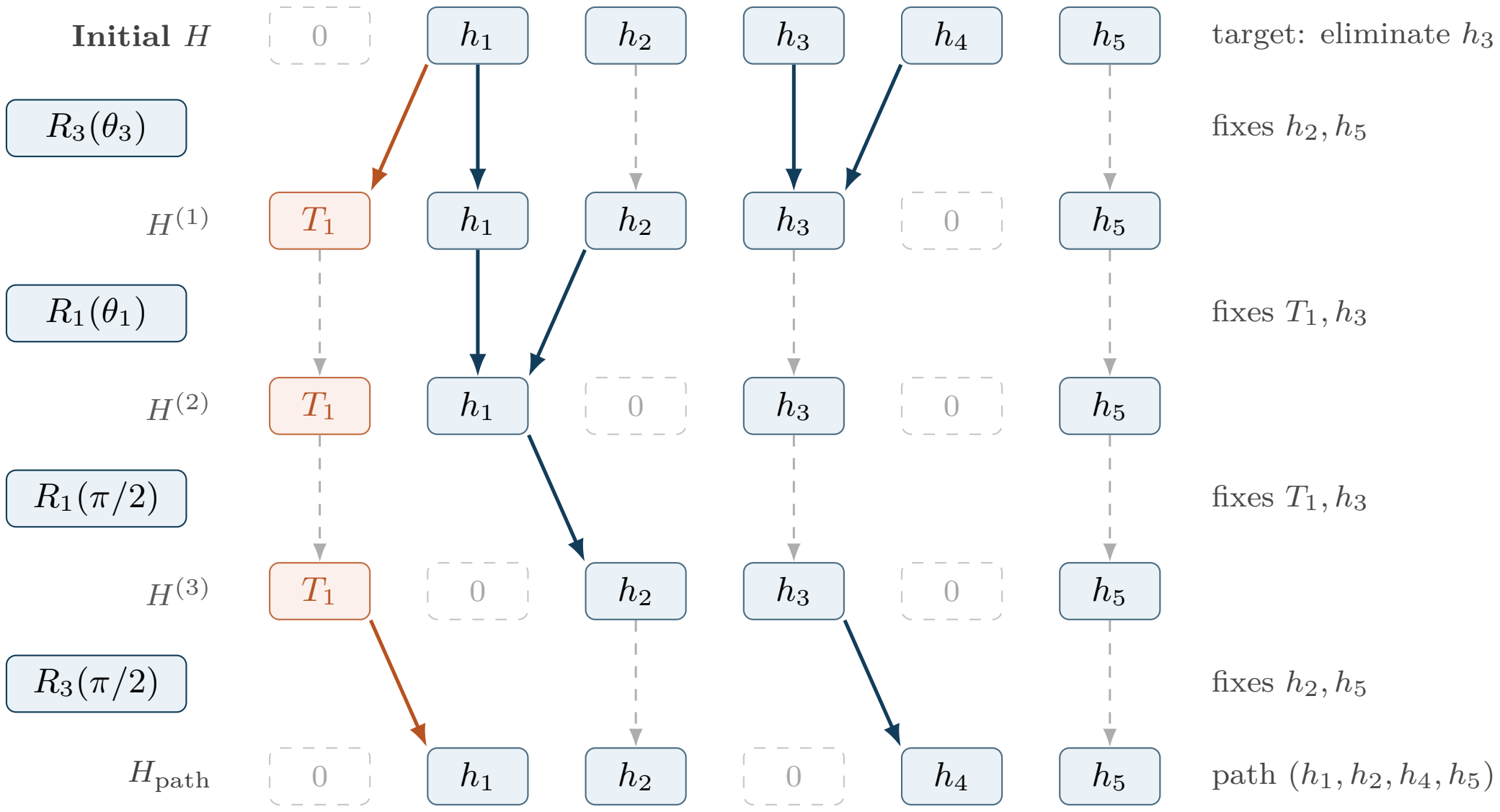

This produces the working Stage~1 sweep for $M=5$. To match the
general descending-and-returning pattern formulated in
Subsection~\ref{sec:ffd_wordview}, we write the $R_1$ step as a descending
rotation $R_1(\theta_1)$ (zeroing $h_2$) followed by a return quarter turn
$R_1(\pi/2)$ (mapping $-r_1 h_1 \mapsto r_1 h_2$ and clearing $h_1$), noting that these
two adjacent gates at the turning point merge into a single gate
$R_1(\theta_1 + \pi/2)$. Figure~\ref{fig:ffd_m5_flow} displays the resulting
Stage~1 operator evolution row by row---showing at each step which operators
are present, which gate acts, and how every active term transforms while the
spectators remain unchanged---and the four explicit steps read as follows
(setting $(c_i,s_i)=(1,0)$ whenever $r_i=0$, as in Theorem~\ref{thm:ffd_sweep}):
\begin{enumerate}[label=\arabic*.,itemsep=2pt]
 \item \emph{Gate $R_3(\theta_3)$} with $r_3 = \sqrt{b_3^2+b_4^2}$,
 $c_3 = -b_3/r_3$, $s_3 = -b_4/r_3$: rotates $b_3 h_3 + b_4 h_4 \mapsto -r_3 h_3$,
 splits $b_1 h_1 \mapsto c_3 b_1 h_1 + s_3 b_1 T_1$, and fixes $h_2, h_5$:
 \[
  H^{(1)} = (c_3 b_1\, h_1 + b_2\, h_2) + s_3 b_1\, T_1 - r_3\, h_3 + b_5\, h_5 .
 \]
 \item \emph{Gate $R_1(\theta_1)$} with $r_1 = \sqrt{b_2^2 + c_3^2 b_1^2}$,
 $c_1 = -c_3 b_1/r_1$, $s_1 = -b_2/r_1$: rotates $c_3 b_1 h_1 + b_2 h_2 \mapsto -r_1 h_1$
 and fixes $T_1, h_3, h_5$:
 \[
  H^{(2)} = -r_1\, h_1 + s_3 b_1\, T_1 - r_3\, h_3 + b_5\, h_5 .
 \]
 \item \emph{Return gate $R_1(\pi/2)$}: maps $-r_1 h_1 \mapsto r_1 h_2$ while
 fixing $T_1, h_3, h_5$ (merging with step~2 into $R_1(\theta_1+\pi/2)$):
 \[
  H^{(3)} = r_1\, h_2 + s_3 b_1\, T_1 - r_3\, h_3 + b_5\, h_5 .
 \]
 \item \emph{Return gate $R_3(\pi/2)$}: since $h_1$ is now absent, maps
 $-r_3 h_3 \mapsto r_3 h_4$ and $s_3 b_1 T_1 \mapsto -s_3 b_1 h_1$ while fixing
 $h_2, h_5$, cancelling the triple completely and eliminating $h_3$:
 \[
  H_{\rm path} = (-s_3 b_1)\, h_1 + r_1\, h_2 + r_3\, h_4 + b_5\, h_5 .
 \]
\end{enumerate}

Because $h_3$ has been eliminated, the four surviving generators
$(h_1, h_2, h_4, h_5)$ anticommute solely along consecutive pairs, so
$H_{\rm path}$ is now in Jordan--Wigner path form; its Stage~2 diagonalization
into pairwise commuting generators is treated in general in
Subsection~\ref{sec:ffd_stage2}.

\begin{figure}[t]
\centering
\begin{tikzpicture}[
  x=1cm, y=1cm,
  font=\footnotesize,
  op/.style={draw=ink!75, fill=softink, rounded corners=2.2pt, minimum width=0.76cm, minimum height=0.46cm, inner sep=1pt, font=\footnotesize},
  trip/.style={draw=copper!85, fill=softcop, rounded corners=2.2pt, minimum width=0.76cm, minimum height=0.46cm, inner sep=1pt, font=\footnotesize\bfseries, text=copper},
  empty/.style={draw=black!22, dashed, rounded corners=2.2pt, minimum width=0.76cm, minimum height=0.46cm, inner sep=1pt, font=\scriptsize, text=black!35},
  gbox/.style={draw=ink, fill=softink, rounded corners=2.2pt, minimum width=1.42cm, minimum height=0.46cm, inner sep=1.5pt, font=\scriptsize},
  qbox/.style={draw=ink, fill=softink, rounded corners=2.2pt, minimum width=1.42cm, minimum height=0.46cm, inner sep=1.5pt, font=\scriptsize},
  spec/.style={-{Latex[length=1.6mm]}, draw=black!30, dashed, line width=0.5pt},
  dact/.style={-{Latex[length=1.9mm]}, draw=ink, line width=0.9pt},
  ract/.style={-{Latex[length=1.9mm]}, draw=ink, line width=0.9pt},
  tact/.style={-{Latex[length=1.9mm]}, draw=copper, line width=0.9pt, preaction={draw=white, line width=2.5pt}},
  note/.style={anchor=west, font=\scriptsize, text=black!72}
]

  \node[anchor=east, font=\scriptsize\bfseries, text=black!75] at (-0.56, 0.00) {Initial $H$};
  \node[op]    (r0c1)  at (0.00, 0.00) {$h_1$};
  \node[empty] (r0c2)  at (1.06, 0.00) {$0$};
  \node[op]    (r0c3)  at (2.12, 0.00) {$h_2$};
  \node[op]    (r0c4)  at (3.18, 0.00) {$h_3$};
  \node[empty] (r0c5)  at (4.24, 0.00) {$0$};
  \node[op]    (r0c6)  at (5.30, 0.00) {$h_4$};
  \node[op]    (r0c7)  at (6.36, 0.00) {$h_5$};
  \node[op]    (r0c8)  at (7.42, 0.00) {$h_6$};
  \node[op]    (r0c9)  at (8.48, 0.00) {$h_7$};
  \node[op]    (r0c10) at (9.54, 0.00) {$h_8$};
  \node[note] at (10.12, 0.00) {target: eliminate $h_6$};

  \node[anchor=east, font=\scriptsize, text=black!65] at (-0.56, -1.45) {$H^{(1)}$};
  \node[op]    (r1c1)  at (0.00, -1.45) {$h_1$};
  \node[empty] (r1c2)  at (1.06, -1.45) {$0$};
  \node[op]    (r1c3)  at (2.12, -1.45) {$h_2$};
  \node[op]    (r1c4)  at (3.18, -1.45) {$h_3$};
  \node[trip]  (r1c5)  at (4.24, -1.45) {$T_4$};
  \node[op]    (r1c6)  at (5.30, -1.45) {$h_4$};
  \node[op]    (r1c7)  at (6.36, -1.45) {$h_5$};
  \node[op]    (r1c8)  at (7.42, -1.45) {$h_6$};
  \node[empty] (r1c9)  at (8.48, -1.45) {$0$};
  \node[op]    (r1c10) at (9.54, -1.45) {$h_8$};

  \node[anchor=east, font=\scriptsize, text=black!65] at (-0.56, -2.90) {$H^{(2)}$};
  \node[op]    (r2c1)  at (0.00, -2.90) {$h_1$};
  \node[trip]  (r2c2)  at (1.06, -2.90) {$T_2$};
  \node[op]    (r2c3)  at (2.12, -2.90) {$h_2$};
  \node[op]    (r2c4)  at (3.18, -2.90) {$h_3$};
  \node[trip]  (r2c5)  at (4.24, -2.90) {$T_4$};
  \node[op]    (r2c6)  at (5.30, -2.90) {$h_4$};
  \node[empty] (r2c7)  at (6.36, -2.90) {$0$};
  \node[op]    (r2c8)  at (7.42, -2.90) {$h_6$};
  \node[empty] (r2c9)  at (8.48, -2.90) {$0$};
  \node[op]    (r2c10) at (9.54, -2.90) {$h_8$};

  \node[anchor=east, font=\scriptsize, text=black!65] at (-0.56, -4.35) {$H^{(3)}$};
  \node[op]    (r3c1)  at (0.00, -4.35) {$h_1$};
  \node[trip]  (r3c2)  at (1.06, -4.35) {$T_2$};
  \node[op]    (r3c3)  at (2.12, -4.35) {$h_2$};
  \node[empty] (r3c4)  at (3.18, -4.35) {$0$};
  \node[trip]  (r3c5)  at (4.24, -4.35) {$T_4$};
  \node[op]    (r3c6)  at (5.30, -4.35) {$h_4$};
  \node[empty] (r3c7)  at (6.36, -4.35) {$0$};
  \node[op]    (r3c8)  at (7.42, -4.35) {$h_6$};
  \node[empty] (r3c9)  at (8.48, -4.35) {$0$};
  \node[op]    (r3c10) at (9.54, -4.35) {$h_8$};

  \node[anchor=east, font=\scriptsize, text=black!65] at (-0.56, -5.80) {$H^{(4)}$};
  \node[op]    (r4c1)  at (0.00, -5.80) {$h_1$};
  \node[trip]  (r4c2)  at (1.06, -5.80) {$T_2$};
  \node[empty] (r4c3)  at (2.12, -5.80) {$0$};
  \node[op]    (r4c4)  at (3.18, -5.80) {$h_3$};
  \node[trip]  (r4c5)  at (4.24, -5.80) {$T_4$};
  \node[op]    (r4c6)  at (5.30, -5.80) {$h_4$};
  \node[empty] (r4c7)  at (6.36, -5.80) {$0$};
  \node[op]    (r4c8)  at (7.42, -5.80) {$h_6$};
  \node[empty] (r4c9)  at (8.48, -5.80) {$0$};
  \node[op]    (r4c10) at (9.54, -5.80) {$h_8$};

  \node[anchor=east, font=\scriptsize, text=black!65] at (-0.56, -7.25) {$H^{(5)}$};
  \node[op]    (r5c1)  at (0.00, -7.25) {$h_1$};
  \node[empty] (r5c2)  at (1.06, -7.25) {$0$};
  \node[op]    (r5c3)  at (2.12, -7.25) {$h_2$};
  \node[op]    (r5c4)  at (3.18, -7.25) {$h_3$};
  \node[trip]  (r5c5)  at (4.24, -7.25) {$T_4$};
  \node[empty] (r5c6)  at (5.30, -7.25) {$0$};
  \node[op]    (r5c7)  at (6.36, -7.25) {$h_5$};
  \node[op]    (r5c8)  at (7.42, -7.25) {$h_6$};
  \node[empty] (r5c9)  at (8.48, -7.25) {$0$};
  \node[op]    (r5c10) at (9.54, -7.25) {$h_8$};

  \node[anchor=east, font=\scriptsize\bfseries, text=black!75] at (-0.56, -8.70) {$H'$};
  \node[op]    (r6c1)  at (0.00, -8.70) {$h_1$};
  \node[empty] (r6c2)  at (1.06, -8.70) {$0$};
  \node[op]    (r6c3)  at (2.12, -8.70) {$h_2$};
  \node[op]    (r6c4)  at (3.18, -8.70) {$h_3$};
  \node[empty] (r6c5)  at (4.24, -8.70) {$0$};
  \node[op]    (r6c6)  at (5.30, -8.70) {$h_4$};
  \node[op]    (r6c7)  at (6.36, -8.70) {$h_5$};
  \node[empty] (r6c8)  at (7.42, -8.70) {$0$};
  \node[op]    (r6c9)  at (8.48, -8.70) {$h_7$};
  \node[op]    (r6c10) at (9.54, -8.70) {$h_8$};
  \node[note] at (10.12, -8.70) {$b'_6=0$ ($\Rightarrow M=5$)};

  \node[gbox] at (-1.52, -0.725) {$R_6(\theta_6)$};
  \node[gbox] at (-1.52, -2.175) {$R_4(\theta_4)$};
  \node[gbox] at (-1.52, -3.625) {$R_2(\theta_2)$};
  \node[qbox] at (-1.52, -5.075) {$R_2(\pi/2)$};
  \node[qbox] at (-1.52, -6.525) {$R_4(\pi/2)$};
  \node[qbox] at (-1.52, -7.975) {$R_6(\pi/2)$};

  \node[note] at (10.12, -0.725) {fixes $h_5, h_8$};
  \node[note] at (10.12, -2.175) {fixes $h_3, T_4, h_6$};
  \node[note] at (10.12, -3.625) {fixes $h_1, T_2, h_4$};
  \node[note] at (10.12, -5.075) {fixes $h_1, T_2, h_4$};
  \node[note] at (10.12, -6.525) {fixes $h_3, T_4, h_6$};
  \node[note] at (10.12, -7.975) {fixes $h_5, h_8$};

  \draw[spec] (r0c1.south)  -- (r1c1.north);
  \draw[spec] (r0c3.south)  -- (r1c3.north);
  \draw[spec] (r0c4.south)  -- (r1c4.north);
  \draw[tact] (r0c6.south west) -- (r1c5.north east);
  \draw[dact] (r0c6.south)  -- (r1c6.north);
  \draw[spec] (r0c7.south)  -- (r1c7.north);
  \draw[dact] (r0c8.south)  -- (r1c8.north);
  \draw[dact] (r0c9.south west) -- (r1c8.north east);
  \draw[spec] (r0c10.south) -- (r1c10.north);

  \draw[spec] (r1c1.south)  -- (r2c1.north);
  \draw[tact] (r1c3.south west) -- (r2c2.north east);
  \draw[dact] (r1c3.south)  -- (r2c3.north);
  \draw[spec] (r1c4.south)  -- (r2c4.north);
  \draw[spec] (r1c5.south)  -- (r2c5.north);
  \draw[dact] (r1c6.south)  -- (r2c6.north);
  \draw[dact] (r1c7.south west) -- (r2c6.north east);
  \draw[spec] (r1c8.south)  -- (r2c8.north);
  \draw[spec] (r1c10.south) -- (r2c10.north);

  \draw[spec] (r2c1.south)  -- (r3c1.north);
  \draw[spec] (r2c2.south)  -- (r3c2.north);
  \draw[dact] (r2c3.south)  -- (r3c3.north);
  \draw[dact] (r2c4.south west) -- (r3c3.north east);
  \draw[spec] (r2c5.south)  -- (r3c5.north);
  \draw[spec] (r2c6.south)  -- (r3c6.north);
  \draw[spec] (r2c8.south)  -- (r3c8.north);
  \draw[spec] (r2c10.south) -- (r3c10.north);

  \draw[spec] (r3c1.south)  -- (r4c1.north);
  \draw[spec] (r3c2.south)  -- (r4c2.north);
  \draw[ract] (r3c3.south east) -- (r4c4.north west);
  \draw[spec] (r3c5.south)  -- (r4c5.north);
  \draw[spec] (r3c6.south)  -- (r4c6.north);
  \draw[spec] (r3c8.south)  -- (r4c8.north);
  \draw[spec] (r3c10.south) -- (r4c10.north);

  \draw[spec] (r4c1.south)  -- (r5c1.north);
  \draw[tact] (r4c2.south east) -- (r5c3.north west);
  \draw[spec] (r4c4.south)  -- (r5c4.north);
  \draw[spec] (r4c5.south)  -- (r5c5.north);
  \draw[ract] (r4c6.south east) -- (r5c7.north west);
  \draw[spec] (r4c8.south)  -- (r5c8.north);
  \draw[spec] (r4c10.south) -- (r5c10.north);

  \draw[spec] (r5c1.south)  -- (r6c1.north);
  \draw[spec] (r5c3.south)  -- (r6c3.north);
  \draw[spec] (r5c4.south)  -- (r6c4.north);
  \draw[tact] (r5c5.south east) -- (r6c6.north west);
  \draw[spec] (r5c7.south)  -- (r6c7.north);
  \draw[ract] (r5c8.south east) -- (r6c9.north west);
  \draw[spec] (r5c10.south) -- (r6c10.north);
\end{tikzpicture}
\caption{Step-by-step operator evolution during Sweep~1 ($m=8$, eliminating
$h_6$) for the $M=8$ open FFD chain, where $T_4 = -h_4 h_6 h_7$ and
$T_2 = -h_2 h_4 h_5$. Both triples coexist in the middle of the sweep
and are cancelled in the return pass, leaving $b'_6 = 0$ and reducing
Sweep~2 to the $M=5$ problem on $h_1,\ldots,h_5$ with $(h_7,h_8)$ invariant. At
the turning point, $R_2(\theta_2)$ and $R_2(\pi/2)$ can be merged into
$R_2(\theta_2+\pi/2)$.}
\label{fig:ffd_m8_flow}
\end{figure}
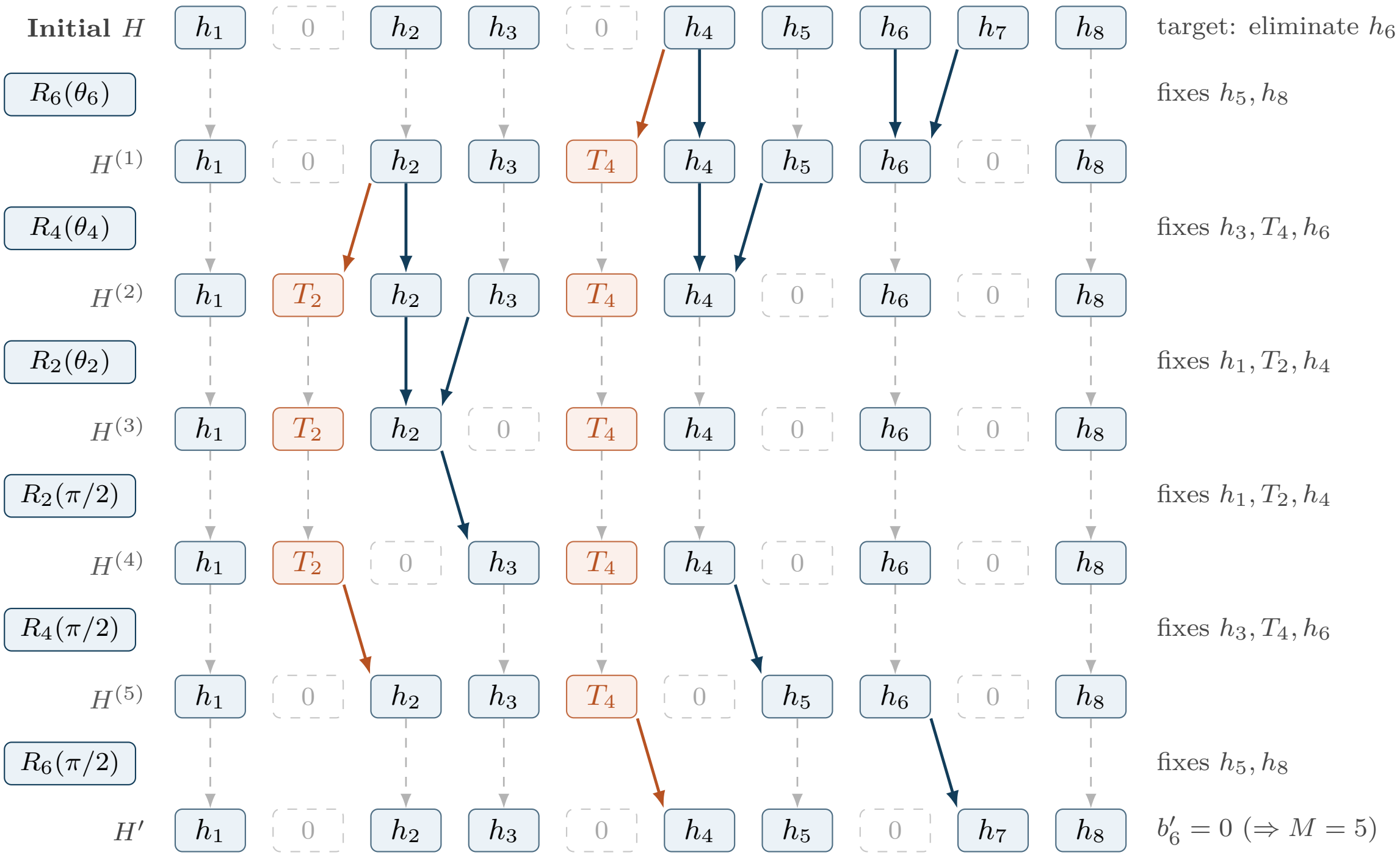

\paragraph{The $M=8$ chain.}
For $H = \sum_{j=1}^8 b_j h_j$, the Stage~1 goal is to eliminate \emph{two}
generators---$h_6$ and $h_3$---so as to reach the six-term path
$(h_1, h_2, h_4, h_5, h_7, h_8)$. This example exhibits both
multiple simultaneous triples inside a single sweep and the decoupling of
successive sweeps on alternating parities, while reducing directly to the $M=5$
chain just solved:
\begin{itemize}[itemsep=2pt]
 \item \emph{Sweep~1 ($m=8$, eliminates $h_6$):} We act on the three even
 pairs $(6,7)$, $(4,5)$, and $(2,3)$, leaving the boundary terms $h_1$ and
 $h_8$ untouched throughout (Figure~\ref{fig:ffd_m8_flow}). In the descending
 pass, $R_6(\theta_6)$ zeroes $h_7$ and creates the triple
 $T_4 = -h_4 h_6 h_7$; next, $R_4(\theta_4)$ fixes $T_4$, zeroes
 $h_5$, and creates a second triple $T_2 = -h_2 h_4 h_5$; finally,
 $R_2(\theta_2)$ fixes $T_4, T_2, h_4, h_6$ and zeroes $h_3$ (creating no new
 triple because $h_1$ commutes with $h_2 h_3$). Notice why zeroing $h_5$ at
 $R_4(\theta_4)$ is vital: $R_2(\theta_2)$ has upper external neighbour
 $h_5$, so zeroing $h_5$ prevents $R_2(\theta_2)$ from creating any
 higher-degree word. The return pass $R_2(\pi/2), R_4(\pi/2), R_6(\pi/2)$
 then maps $h_2\mapsto -h_3$ (sending $-r_2 h_2\mapsto r_2 h_3$),
 $T_2\mapsto -h_2$, $h_4\mapsto -h_5$, $T_4\mapsto -h_4$, and
 $h_6\mapsto -h_7$, cancelling both triples and setting $b'_6 = 0$.
 \item \emph{Sweep~2 ($m=5$, reduction to the $M=5$ problem):} Because Sweep~1
 has eliminated $h_6$ ($b'_6 = 0$), the remaining problem reduces directly to
 the $M=5$ case just solved. Indeed, both gates $R_1$ and $R_3$ used in the
 $M=5$ sweep commute with the two tail operators $h_7$ and $h_8$, while the
 sole upper external neighbour $h_6$ of $R_3$ is absent from the Hamiltonian.
 The tail $(h_7, h_8)$ therefore remains invariant, and running the
 exact $M=5$ sweep $R_3(\theta_3)$, $R_1(\theta_1)$, $R_1(\pi/2)$,
 $R_3(\pi/2)$ on the updated couplings of $h_1,\ldots,h_5$ eliminates $h_3$
 and leaves the six-term path $(h_1, h_2, h_4, h_5, h_7, h_8)$.
\end{itemize}

The resulting six-term Jordan--Wigner path $(h_1, h_2, h_4, h_5, h_7, h_8)$
is then diagonalized in Stage~2 (Subsection~\ref{sec:ffd_stage2}) into three
commuting generators $e_0 h_1 + e_1 h_4 + e_2 h_7$.

\subsection{General Stage 1 recursion and sweep theorem}\label{sec:ffd_wordview}

Once the $M=5$ and $M=8$ examples are understood, Stage~1 for an arbitrary
chain length $M$ follows by \emph{recursion} on the active prefix
length $m$:
\begin{itemize}[itemsep=2pt]
 \item \emph{Recursion step ($M \to M-3$).} The first sweep acts on the full
 chain ($m=M$), eliminates $h_{M-2}$ ($b'_{M-2} = 0$), and returns strictly
 to $\mathrm{span}\{h_1,\ldots,h_M\}$. Because $h_{M-2}$ is now absent, the
 last two terms $h_{M-1}$ and $h_M$ commute with every gate $R_j$ used in all
 subsequent sweeps on the prefix $1,\ldots,M-3$ (every such gate has
 $j\le M-5$, so by~\eqref{eq:ffd_four} its highest anticommuting site is
 $j+3 \le M-2$, where $b'_{M-2}=0$). The tail
 $(h_{M-1}, h_M)$ is therefore fixed throughout all subsequent sweeps, and the
 remaining problem
 reduces identically to a shorter FFD chain of length $m = M-3$. Iterating
 this reduction for $m = M, M-3, M-6, \ldots \ge 3$ eliminates every third
 generator and reaches the Jordan--Wigner path in
 $\sum_{m} (2\lfloor(m-1)/2\rfloor - 1) = M^2/6 + O(M)$ elementary $R_i$
 gates (merging the descending and return rotations at each sweep's bottom
 turning point).
 \item \emph{Structure of a single sweep.} On any active prefix $1,\ldots,m$
 with $b_{m+1}=0$, we pair adjacent bonds on the single parity
 $i = m-2, m-4, \ldots > 0$. In the \emph{descending pass}, stepping downward
 by $2$ from $i=m-2$, each rotation $R_i(\theta_i)$ zeroes $h_{i+1}$ while
 splitting the lower external neighbour $h_{i-2}$ into $h_{i-2}$ plus one
 three-letter word $T_{i-2} = -h_{i-2} h_i h_{i+1}$. Because
 $h_{i+1}$ is zeroed before $R_{i-2}$ acts, every subsequent descending gate
 commutes with both $h_i$ and $T_i$, stopping any further word growth. In the
 \emph{return pass}, sweeping back upward with fixed quarter turns
 $R_i(\pi/2)$ moves each surviving $-r_i h_i \mapsto +r_i h_{i+1}$ and maps
 every triple $T_i = (h_{i+2} h_{i+3}) h_i \mapsto (h_{i+2} h_{i+3})^2 h_i = -h_i$ back onto its
 original generator, while at the top pair $i=m-2$ no triple was created so
 $b'_{m-2}=0$.
\end{itemize}

The following theorem records the exact rotation angles and updated couplings
for a single sweep.

\begin{theorem}[One FFD elimination sweep]\label{thm:ffd_sweep}
In the open FFD algebra~\eqref{eq:ffd_alg}, fix a prefix length $m$ with
$3\le m\le M$ such that $b_{m+1}=0$ (taking $b_k=0$ for $k>M$). Initialize
$(c_m,s_m)=(1,0)$ and, for $i = m-2, m-4, \ldots > 0$ in decreasing order,
define
\begin{equation}\label{eq:ffd_angles}
 r_i = \sqrt{b_{i+1}^2 + c_{i+2}^2 b_i^2},\qquad
 (c_i, s_i) = (\cos\theta_i,\sin\theta_i)
 = \begin{cases}
  \big(-c_{i+2} b_i,\; -b_{i+1}\big)/r_i, & r_i > 0,\\
  (1,0), & r_i = 0.
 \end{cases}
\end{equation}
Apply the descending sequence $R_i(\theta_i)$ for $i=m-2,m-4,\ldots>0$,
followed by the return sequence $R_i(\pi/2)$ in increasing order of the same
indices $i$. Then the conjugated Hamiltonian remains a linear combination of
the original generators $h_1,\ldots,h_M$, with all coefficients outside the
selected pairs $(i,i+1)$ unchanged and each selected pair updated to
\begin{equation}\label{eq:ffd_update}
 b'_i = -s_{i+2}\, b_i,\qquad b'_{i+1} = r_i .
\end{equation}
In particular, $b'_{m-2} = -s_m b_{m-2} = 0$.
\end{theorem}

\begin{proof}
Track each selected pair $(h_i, h_{i+1})$ ($i = m-2, m-4, \ldots > 0$)
directly in the word basis using~\eqref{eq:ffd_four}--\eqref{eq:ffd_ext_left}:
\begin{enumerate}[label=\arabic*.,itemsep=2pt]
 \item \emph{Arrival of $R_{i+2}(\theta_{i+2})$.} For every lower
 pair $i\le m-4$, by~\eqref{eq:ffd_four} the only higher gate in the sweep
 touching $(h_i, h_{i+1})$ is $R_{i+2}(\theta_{i+2})$, which fixes $h_{i+1}$
 and splits $b_i h_i \mapsto c_{i+2} b_i h_i + s_{i+2} b_i T_i$, with
 $T_i = (h_{i+2} h_{i+3}) h_i = -h_i h_{i+2} h_{i+3}$. At the top
 pair $i=m-2$, no higher gate acts (consistent with $c_m=1, s_m=0$), so the
 pair enters step~2 unchanged with no triple term.
 \item \emph{Descending gate $R_i(\theta_i)$.} For $i\le m-4$,
 by~\eqref{eq:ffd_four} the generator $h_i h_{i+1}$ anticommutes with $h_i$
 and $h_{i+3}$ and commutes with $h_{i+2}$, so it \emph{commutes} with
 $T_i = -h_i h_{i+2} h_{i+3}$. On $\mathrm{span}\{h_i, h_{i+1}\}$, the
 angle~\eqref{eq:ffd_angles} maps
 $c_{i+2} b_i h_i + b_{i+1} h_{i+1} \mapsto -r_i h_i$ (zeroing $h_{i+1}$).
 Every lower descending gate $R_{i-2}, R_{i-4}, \ldots$ commutes with
 $h_i$ (and, for $i\le m-4$, with all three factors of $T_i$),
 leaving the transformed pair invariant until the return pass.
 \item \emph{Return pass.} Gate $R_i(\pi/2)$ fixes $T_i$ (when
 $i\le m-4$) and sends $-r_i h_i \mapsto -r_i (h_i h_{i+1}) h_i = r_i h_{i+1}$;
 next, for $i\le m-4$, gate $R_{i+2}(\pi/2)$ fixes $h_{i+1}$ and
 sends $s_{i+2} b_i T_i$ to $-s_{i+2} b_i h_i$ via
 $(h_{i+2} h_{i+3})^2 = -\id$
 (while at $i=m-2$ no further return gate acts).
\end{enumerate}
In summary, every lower selected pair ($i\le m-4$)
transforms in two lines as
\begin{equation}\label{eq:ffd_twoline}
 b_i h_i + b_{i+1} h_{i+1}
 \;\xrightarrow{\text{descending}}\;
 -r_i h_i + s_{i+2} b_i T_i
 \;\xrightarrow{\text{return}}\;
 r_i h_{i+1} - s_{i+2} b_i h_i ,
\end{equation}
whereas the top pair ($i=m-2$) omits the triple term altogether and
transforms as
$b_{m-2} h_{m-2} + b_{m-1} h_{m-1}
\xrightarrow{\text{descending}} -r_{m-2} h_{m-2}
\xrightarrow{\text{return}} r_{m-2} h_{m-1}$
(giving $b'_{m-2}=0$, in agreement with~\eqref{eq:ffd_update} at $s_m=0$).
Finally, every unpaired generator present in $H$ commutes with every gate $R_i$
of the sweep: by~\eqref{eq:ffd_four}, $h_m$ lies outside
$\{m-4,m-2,m-1,m+1\}$, $h_1$ (for even $m$) lies outside $\{0,2,3,5\}$, and
every site $j > m+1$ lies beyond the highest anticommuting index
$(m-2)+3 = m+1$ of the sweep, whereas the remaining unpaired generator
$h_{m+1}$ (which anticommutes with $R_{m-2}$ when $m < M$) has coefficient
$b_{m+1}=0$ by hypothesis. This proves~\eqref{eq:ffd_update}.
\end{proof}

Across the entire Stage~1 reduction, the only operators outside
$\mathrm{span}\{h_1,\ldots,h_M\}$ that ever appear are the triples
$T_i = -h_i h_{i+2} h_{i+3}$ ($1$ triple for $M=5$ and $M-5$ distinct triples
for $M\ge 6$, with at most $\lfloor(M-3)/2\rfloor$ present simultaneously, so
at most $2M-4$ basis words in total out of $2^M$), keeping the intermediate
operator support strictly linear at every individual gate.

\subsection{Stage 2: Diagonalizing the Jordan--Wigner path}\label{sec:ffd_stage2}

After all Stage~1 sweeps finish, the surviving indices $t_1 < t_2 < \cdots < t_L$
($L = M - \lfloor M/3\rfloor$) have alternating gaps $1$ and $2$
($t_{a+2} = t_a + 3$), so only consecutive surviving generators $p_a = h_{t_a}$
($1\le a\le L$) anticommute, and the transformed Hamiltonian takes
the Jordan--Wigner path form
$H_{\rm path} = \sum_{j=1}^M \tilde b_j h_j = \sum_{a=1}^L \tilde b_{t_a} p_a$,
where $\tilde b = (\tilde b_1,\ldots,\tilde b_M)\in\mathbb{R}^M$ denotes the
post-Stage~1 coupling vector (with $\tilde b_j = 0$ at every deleted site
$j\notin\{t_1,\ldots,t_L\}$). Representing the path algebra faithfully by $L+1$
formal Majoranas $p_a = \ii\gamma_a \gamma_{a+1}$ and splitting $\gamma$ into
odd and even indices reduces
$H_{\rm path} = \ii\gamma_{\rm odd}^T C\gamma_{\rm even}$ to a real
$\lceil(L+1)/2\rceil\times S$ bidiagonal coupling matrix $C$ with nonzero
entries $C_{k,k} = \tilde b_{t_{2k-1}}$ ($1\le k\le S$) and
$C_{k+1,k} = -\tilde b_{t_{2k}}$ ($1\le k\le \lfloor L/2\rfloor$). Computing its singular-value decomposition with proper orthogonal factors
$O_{\rm o}\in\SO(\lceil(L+1)/2\rceil)$ and $O_{\rm e}\in\SO(S)$, we factor
$O_{\rm o}$ and $O_{\rm e}$ into $O(M^2)$ adjacent Givens rotations. Every
adjacent plane rotation in either parity is generated by
$p_a p_{a+1} = -\gamma_a\gamma_{a+2}$, which is
either directly an original gate $R_j(\phi)$ (when $t_{a+1} = j+1$) or a
three-gate bridge across a deleted bond (when $t_{a+1} = j+2$):
\begin{equation}\label{eq:ffd_bridge}
 \exp\!\left(\frac{\phi}{2} h_j h_{j+2}\right)
 = R_j(\pi/2)\, R_{j+1}(\phi)\, R_j(-\pi/2).
\end{equation}
Indeed, by~\eqref{eq:ffd_four}, $R_j(\pi/2)$ maps
$h_{j+1}\mapsto (h_j h_{j+1}) h_{j+1}=h_j$
and fixes $h_{j+2}$ (which anticommutes with both $h_j$ and $h_{j+1}$), so
conjugating $R_{j+1}(\phi)$ bridges the deleted site $j+1$. At the end of
Stage~2 only the odd-indexed path terms survive, yielding a sum of pairwise
commuting original generators:
\begin{equation}\label{eq:ffd_final}
 U H U^\dagger = \sum_{k=0}^{\lceil M/3\rceil - 1} e_k\, h_{\ell + 3k},
 \qquad \ell = \begin{cases} 2, & 3\mid M,\\ 1, & 3\nmid M, \end{cases}
\end{equation}
with real (possibly signed or zero) fields $e_k$, in $O(M^2)$ elementary
gates $R_j$ across both stages.

\subsection{Revisiting Fendley's transfer matrix}\label{sec:ffd_transfer}

Notice that the two-stage reduction of Subsections~\ref{sec:ffd_examples}--\ref{sec:ffd_stage2}
solves the open FFD chain completely from first principles, without ever
introducing Fendley's nonlocal commuting charges, transfer matrix, or
independence polynomial~\cite{Fendley}. Stage~1 proves free-fermion
solvability directly by constructing an explicit unitary equivalence to the
nearest-neighbour Jordan--Wigner path $H_{\rm path}$ in $M^2/6+O(M)$ elementary
rotations, and Stage~2 extracts all single-particle energies $|e_k|$ as the
singular values of the real bidiagonal $\lceil(L+1)/2\rceil\times S$ coupling
matrix $C$ between the odd and even path Majoranas ($S = \lceil M/3\rceil = \lfloor(L+1)/2\rfloor$).
Aside from yielding the diagonalizing circuit $U$, this provides an
elementary proof of the free-fermion spectrum and an $O(M^2)$ classical
reduction of the spectral problem to a bidiagonal singular-value problem,
bypassing root-finding for high-degree polynomials.
This complements Fendley's transfer-matrix method.

It is then natural to ask how our elementary rotations interact with Fendley's
original transfer matrix and transfer polynomial~\cite{Fendley}.
To make this comparison precise, we first introduce these objects
explicitly.

For any real coupling vector $b = (b_1,\ldots,b_M)\in\mathbb{R}^M$
(writing $H(b) = \sum_{j=1}^M b_j h_j$), let $\mathcal{I}(P_M^2)$
denote the collection of independent sets of $P_M^2$---that is, subsets
$I\subseteq\{1,\ldots,M\}$ with $|j-j'|\ge 3$ for distinct $j,j'\in I$, so
that the corresponding generators $h_j$ pairwise commute. Fendley's commuting
charges and transfer matrix are defined inside $\mathcal{A}(P_M^2)$ by
\begin{equation}\label{eq:ffd_TM}
 T_M(u;b) = \sum_{r=0}^S (-u)^r Q_M^{(r)}(b),
 \qquad
 Q_M^{(r)}(b) = \sum_{\substack{I\in\mathcal{I}(P_M^2)\\ |I|=r}}
 \prod_{j\in I} (b_j h_j),
\end{equation}
with $Q_M^{(0)}(b) = \id$ and $Q_M^{(1)}(b) = H(b)$, and their scalar partner
is the weighted independence (transfer) polynomial
\begin{equation}\label{eq:ffd_PM}
 P_M(u^2;b) = \sum_{r=0}^S (-u^2)^r
 \sum_{\substack{I\in\mathcal{I}(P_M^2)\\ |I|=r}}
 \prod_{j\in I} b_j^2 .
\end{equation}
As established in Ref.~\cite{Fendley}, these operators satisfy the
commutation and inversion identities
\begin{equation}\label{eq:ffd_TM_id}
 [T_M(u;b), T_M(v;b)] = 0,
 \qquad
 T_M(u;b)\,T_M(-u;b) = P_M(u^2;b)\,\id .
\end{equation}
For nonzero couplings, the $S$ roots $u_a^2 > 0$ of
$P_M(u^2;b) = 0$ are real and positive, and their inverse square roots give the
single-particle energies $\varepsilon_a = u_a^{-1} > 0$ (extending by
continuity to $\varepsilon_a \ge 0$ for arbitrary $b\in\mathbb{R}^M$). The
transfer polynomial and the many-body eigenvalues of $H(b)$ are thus related by
\begin{equation}\label{eq:ffd_PM_roots}
 P_M(u^2;b) = \prod_{a=1}^S (1 - u^2 \varepsilon_a^2),
 \qquad
 E_{\boldsymbol{s}}(b) = \sum_{a=1}^S s_a \varepsilon_a
 \quad (s_a \in \{\pm 1\}).
\end{equation}
Because~\eqref{eq:ffd_TM_id} consists of polynomial identities in
$(b_1,\ldots,b_M)$, both relations remain valid whenever any subset of
couplings vanishes; in particular, for the post-Stage~1 coupling vector
$\tilde b$ introduced in Subsection~\ref{sec:ffd_stage2} (with $\tilde b_j = 0$
at every deleted site $j\notin\{t_1,\ldots,t_L\}$), $T_M(u;\tilde b)$ and
$P_M(u^2;\tilde b)$ reduce directly to the transfer matrix
$T_{P_L}(u;\tilde b)$ and independence polynomial $P_{P_L}(u^2;\tilde b)$ of
the surviving chordless path $P_L$. Since the resulting Jordan--Wigner
free-fermion model $H_{\rm path} = H(\tilde b)$ falls into the same
transfer-matrix framework, its single-particle energies are likewise determined
by the roots of $P_{P_L}(u^2;\tilde b) = P_M(u^2;\tilde b)$. Because Stage~1 is
a unitary similarity transformation preserving the spectrum, we expect the two
polynomials $P_M(u^2;b)$ and $P_{P_L}(u^2;\tilde b)$ to coincide; it is
therefore natural to ask how this equality---and the compatibility of the full
transfer matrix $T_M(u;b)$---is realized directly through our similarity
transformations.

\begin{theorem}[Transfer-matrix covariance under Stage~1]\label{thm:ffd_transfer}
For arbitrary real couplings $b\in\mathbb{R}^M$ (including vanishing couplings
and zero pivots):
\begin{enumerate}[label=(\roman*),itemsep=2pt,topsep=4pt]
 \item Every single Stage~1 sweep $V$ of Theorem~\ref{thm:ffd_sweep} on active
 prefix length $m$ ($3\le m\le M$, with $b_{m+1}=0$) conjugates Fendley's
 transfer matrix covariantly inside $\mathcal{A}(P_M^2)$:
 \begin{equation}\label{eq:ffd_TM_sweep}
  V\,T_M(u;b)\,V^\dagger = T_M(u;b'),
 \end{equation}
 where $b'$ is the updated coupling vector of~\eqref{eq:ffd_update}.
 \item Iterating over all Stage~1 sweeps, the full Stage~1 unitary $U_1$
 satisfies
 \begin{equation}\label{eq:ffd_TM_stages}
  U_1\,T_M(u;b)\,U_1^\dagger = T_{P_L}(u;\tilde b),
 \end{equation}
 and Fendley's transfer polynomial coincides with that of the intermediate
 Jordan--Wigner path $H_{\rm path} = H(\tilde b)$:
 \begin{equation}\label{eq:ffd_PM_path}
  P_M(u^2;b) = P_{P_L}(u^2;\tilde b) = \prod_{k=0}^{S-1} (1 - u^2 e_k^2).
 \end{equation}
\end{enumerate}
\end{theorem}

The representation-independent algebraic proof of
Theorem~\ref{thm:ffd_transfer} inside $\mathcal{A}(P_M^2)$ is given in
Appendix~\ref{sec:transfer_proof}.
Thus the single-particle energies can equally well be obtained from the
transfer polynomial $P_{P_L}(u^2;\tilde b)$ of the intermediate Jordan--Wigner
chain $H_{\rm path}$. Moreover, as shown by Elman, Chapman, and
Flammia~\cite{ECF} in connecting the $\ecf$ transfer-matrix framework with
Jordan--Wigner line-graph models~\cite{CF}, for any quadratic Majorana
Hamiltonian $H = \tfrac{\ii}{2}\sum_{a,b} A_{ab}\gamma_a\gamma_b$ with real
skew-symmetric coupling matrix $A$ whose frustration graph is an
even-hole-free line graph $G = L(R)$, the weighted independence polynomial
coincides directly with the secular determinant,
\begin{equation}\label{eq:ffd_PM_detA}
 P_G(u^2) = \det(\id - \ii u A).
\end{equation}
Applied to the chordless path $H_{\rm path}$, this identifies
$P_{P_L}(u^2;\tilde b) = \det(\id_{L+1} - \ii u A)$ directly with the secular
determinant of the single-particle Majorana matrix of the reduced chain.

\section{Alternative derivation via supersymmetry-type root generators}\label{sec:ffd_xview}

The word-basis proof of Theorem~\ref{thm:ffd_sweep} in Section~\ref{sec:ffd}
verifies by direct computation that each sweep closes inside the span of the
original generators $h_i$ and the triples $T_i$, yet it does not by itself
explain why the operator subspace dimension remains linear in $M$ despite the
non-line-graph frustration graph $P_M^2$. In this section we give a second,
structural derivation of Theorem~\ref{thm:ffd_sweep} that makes this linear
closure transparent and simultaneously sets up the algebraic framework used in
Section~\ref{sec:aux} to diagonalize the auxiliary fermionic symmetry charges.

In his study of the full symmetry algebra of the FFD model,
Fendley~\cite[Sec.~4.1]{Fendley} introduced $M+1$ supersymmetry-type Hermitian
involutions $x_1,\ldots,x_{M+1}$ satisfying the exchange law
\begin{equation}\label{eq:ffd_xlaw}
 x_i^2 = \id,\qquad
 x_i x_j = \begin{cases}
  +x_j x_i, & |i-j| = 1,\\
  -x_j x_i, & |i-j| \ge 2,
 \end{cases}
\end{equation}
which factor every Hamiltonian generator and edge product as
\begin{equation}\label{eq:ffd_xhK}
 h_i = x_i x_{i+1} \quad (1\le i\le M),\qquad
 h_i h_{i+1} = x_i x_{i+2} \quad (1\le i\le M-1).
\end{equation}
(The same operators appear as unweighted string variables in Vernier and
Piroli~\cite{VP}.) In Fendley's $(M+2)$-qubit spin representation
$h_i = Z_i Z_{i+1} X_{i+2}$ (Section~\ref{sec:ffd_phys}), they are realized
concretely by the Pauli strings
\begin{equation}\label{eq:ffd_xspin}
 x_i = \ii X_{<i+2} Z_i = X_{<i} Y_i X_{i+1},
 \qquad X_{<i} = \prod_{j=1}^{i-1} X_j,
\end{equation}
while Vernier and Piroli's $M$-qubit realization is given in
Section~\ref{sec:aux}. Here we work directly with these operators, and our
algebraic derivation below is representation-independent.

Because the operators $x_1,\ldots,x_{M+1}$ do not lie inside
$\mathcal{A}(P_M^2)$ itself, ensuring their existence independently of any spin
representation requires enlarging the abstract algebra $\mathcal{A}(P_M^2)$ by
a single formal Hermitian involution $x_1$ obeying the commutation relations
\begin{equation}\label{eq:ffd_xseed}
 x_1^2 = \id,\qquad
 x_1 h_k = \begin{cases}
  +h_k x_1, & k = 1 \text{ or } k \ge 3,\\
  -h_k x_1, & k = 2,
 \end{cases}
\end{equation}
and defining the remaining letters recursively by
\begin{equation}\label{eq:ffd_xdef}
 x_{i+1} = x_i h_i \quad (1\le i\le M),
 \qquad\text{so that}\qquad
 x_i = x_1 h_1 h_2 \cdots h_{i-1} \quad (2\le i\le M+1).
\end{equation}

From~\eqref{eq:ffd_alg} and~\eqref{eq:ffd_xseed}--\eqref{eq:ffd_xdef}, one
checks directly that every $x_i$ is a Hermitian involution and that any pair
telescopes to $x_i x_j = h_i h_{i+1}\cdots h_{j-1}$ ($1\le i<j\le M+1$).
Squaring this product produces one minus sign for every edge of $P_M^2$ in
$[i,j-1]$; since $P_l^2$ has $0$ edges for $l=1$ and $2l-3$ (always odd) edges
for every $l\ge 2$, this yields the exchange law~\eqref{eq:ffd_xlaw} and the
factorizations~\eqref{eq:ffd_xhK}.

Two structural properties follow directly from~\eqref{eq:ffd_xlaw}--\eqref{eq:ffd_xhK}:
\begin{itemize}[itemsep=2pt]
 \item The even-indexed letters $\{x_2, x_4, x_6, \ldots\}$ are mutually
 anticommuting Majorana operators, and so are the odd-indexed letters
 $\{x_1, x_3, x_5, \ldots\}$.
 \item Under conjugation $X \mapsto R_i(\theta) X R_i(\theta)^\dagger$, each
 gate $R_i(\theta) = \exp(\tfrac{\theta}{2} x_i x_{i+2})$ acts on the
 same-parity set $\{x_j : j\equiv i\pmod 2\}$ as a standard two-coordinate
 orthogonal rotation in the $(x_i, x_{i+2})$ plane while leaving all other
 letters $x_j$ ($j\equiv i\pmod 2$, $j\notin\{i,i+2\}$) invariant (since every
 such $x_j$ anticommutes with both $x_i$ and $x_{i+2}$).
\end{itemize}
However, $R_i(\theta)$ does \emph{not} commute with all letters of the
\emph{opposite} parity: by~\eqref{eq:ffd_xlaw}, $x_{i-1}$ commutes with $x_i$
and anticommutes with $x_{i+2}$, while $x_{i+3}$ anticommutes with $x_i$ and
commutes with $x_{i+2}$, so $h_i h_{i+1} = x_i x_{i+2}$ anticommutes with both
$x_{i-1}$ and $x_{i+3}$.

To see why a sweep restricted to a single parity of indices nevertheless
preserves a linearly growing subspace of operators, we group each pair
$(h_i, h_{i+1})$ using the composite anti-Hermitian operator
\begin{equation}\label{eq:ffd_Ci}
 C_i = x_i x_{i+1} x_{i+2} = x_i h_{i+1} = h_i x_{i+2},
 \qquad C_i^\dagger = -C_i,\qquad C_i^2 = -\id.
\end{equation}
(Note that $C_i$ itself lies outside $\mathcal{A}(P_M^2)$ because it carries
one factor of $x_1$, yet the circuit never needs to implement $C_i$.) From the
exchange law~\eqref{eq:ffd_xlaw}, every $x_j$ of the same parity as $i$
anticommutes with $C_i$ ($\{x_j, C_i\} = 0$). Since each edge product
$h_j h_{j+1} = x_j x_{j+2}$ with $j\equiv i\pmod 2$ is a product of two such
letters, it commutes with $C_i$, and consequently every gate $R_j(\theta)$ in
the sweep commutes with every $C_i$ of that sweep:
\begin{equation}\label{eq:ffd_Ci_comm}
 [h_j h_{j+1},\, C_i] = [x_j x_{j+2},\, C_i] = 0,\qquad
 [R_j(\theta),\, C_i] = 0
 \qquad (j \equiv i \bmod 2).
\end{equation}

Now substitute $h_i = -x_{i+2} C_i$ and $h_{i+1} = x_i C_i$. The weighted pair
becomes a two-component vector in the $(x_i, x_{i+2})$ plane multiplying the
invariant right-factor $C_i$:
\begin{equation}\label{eq:ffd_vec}
 b_i h_i + b_{i+1} h_{i+1} = \big(b_{i+1}\, x_i - b_i\, x_{i+2}\big)\, C_i .
\end{equation}
Because every gate $R_j(\theta) = \exp(\tfrac{\theta}{2} x_j x_{j+2})$ of the
sweep commutes with $C_i$ and rotates the $(x_j, x_{j+2})$ plane, tracking each
interior selected pair ($i \le m-4$) in~\eqref{eq:ffd_vec} through the
descending and return passes reduces to four planar rotations on the
$(x_i, x_{i+2}, x_{i+4})$ coordinates:
\begin{align}\label{eq:ffd_xchain}
 \big(b_{i+1}\, x_i - b_i\, x_{i+2}\big) C_i
 &\;\xrightarrow{R_{i+2}(\theta_{i+2})}\;
 \big(b_{i+1}\, x_i - c_{i+2} b_i\, x_{i+2} + s_{i+2} b_i\, x_{i+4}\big) C_i \nonumber\\
 &\;\xrightarrow{\;\;R_i(\theta_i)\;\;}\;
 \big(r_i\, x_{i+2} + s_{i+2} b_i\, x_{i+4}\big) C_i \nonumber\\
 &\;\xrightarrow{\;R_i(\pi/2)\;}\;
 \big(r_i\, x_i + s_{i+2} b_i\, x_{i+4}\big) C_i \nonumber\\
 &\;\xrightarrow{R_{i+2}(\pi/2)}\;
 \big(r_i\, x_i + s_{i+2} b_i\, x_{i+2}\big) C_i
 = r_i h_{i+1} - s_{i+2} b_i h_i .
\end{align}
Here the intermediate term
$x_{i+4} C_i = (x_{i+2} x_{i+4})(x_i x_{i+1}) = -h_i h_{i+2} h_{i+3}$ is
precisely the triple $T_i$ of Section~\ref{sec:ffd}. Zeroing the $x_i$
component at the second arrow ensures that all lower descending gates
$R_{i-2}, R_{i-4}, \ldots$ act trivially on this pair. At the top pair
$i=m-2$, no $R_{i+2}$ gates act and the $x_{i+4} C_i$ term is absent
altogether (so no out-of-range coordinate is invoked), leaving
$r_{m-2} x_{m-2} C_{m-2} = r_{m-2} h_{m-1}$ and $b'_{m-2}=0$, thereby
reproducing~\eqref{eq:ffd_update}.

\begin{figure}[t]
\centering
\begin{tikzpicture}[
  x=1cm, y=1cm,
  font=\footnotesize,
  op/.style={draw=ink!75, fill=softink, rounded corners=2.2pt, minimum width=1.04cm, minimum height=0.50cm, inner sep=1.5pt, font=\footnotesize},
  trip/.style={draw=copper!85, fill=softcop, rounded corners=2.2pt, minimum width=1.04cm, minimum height=0.50cm, inner sep=1.5pt, font=\footnotesize\bfseries, text=copper},
  empty/.style={draw=black!22, dashed, rounded corners=2.2pt, minimum width=1.04cm, minimum height=0.50cm, inner sep=1.5pt, font=\scriptsize, text=black!35},
  gbox/.style={draw=ink, fill=softink, rounded corners=2.2pt, minimum width=2.05cm, minimum height=0.50cm, inner sep=2pt, font=\scriptsize},
  qbox/.style={draw=ink, fill=softink, rounded corners=2.2pt, minimum width=2.05cm, minimum height=0.50cm, inner sep=2pt, font=\scriptsize},
  spec/.style={-{Latex[length=1.6mm]}, draw=black!30, dashed, line width=0.5pt},
  dact/.style={-{Latex[length=1.9mm]}, draw=ink, line width=0.9pt},
  ract/.style={-{Latex[length=1.9mm]}, draw=ink, line width=0.9pt},
  tact/.style={-{Latex[length=1.9mm]}, draw=copper, line width=0.9pt, preaction={draw=white, line width=2.5pt}},
  colhdr/.style={font=\scriptsize, text=black!50}
]

  \node[colhdr] at (0.00,  0.54) {$h_1$};
  \node[colhdr] at (1.24,  0.54) {$T_2$};
  \node[colhdr] at (2.48,  0.54) {$h_2$};
  \node[colhdr] at (3.72,  0.54) {$h_3$};
  \node[colhdr] at (4.96,  0.54) {$T_4$};
  \node[colhdr] at (6.20,  0.54) {$h_4$};
  \node[colhdr] at (7.44,  0.54) {$h_5$};
  \node[colhdr] at (8.68,  0.54) {$h_6$};
  \node[colhdr] at (9.92,  0.54) {$h_7$};
  \node[colhdr] at (11.16, 0.54) {$h_8$};

  \node[anchor=east, font=\scriptsize\bfseries, text=black!75] at (-0.68, 0.00) {Initial $H$};
  \node[op]    (r0c1)  at (0.00,  0.00) {$x_1 x_2$};
  \node[empty] (r0c2)  at (1.24,  0.00) {$0$};
  \node[op]    (r0c3)  at (2.48,  0.00) {$x_4 C_2$};
  \node[op]    (r0c4)  at (3.72,  0.00) {$x_2 C_2$};
  \node[empty] (r0c5)  at (4.96,  0.00) {$0$};
  \node[op]    (r0c6)  at (6.20,  0.00) {$x_6 C_4$};
  \node[op]    (r0c7)  at (7.44,  0.00) {$x_4 C_4$};
  \node[op]    (r0c8)  at (8.68,  0.00) {$x_8 C_6$};
  \node[op]    (r0c9)  at (9.92,  0.00) {$x_6 C_6$};
  \node[op]    (r0c10) at (11.16, 0.00) {$x_8 x_9$};

  \node[anchor=east, font=\scriptsize, text=black!65] at (-0.68, -1.48) {$H^{(1)}$};
  \node[op]    (r1c1)  at (0.00,  -1.48) {$x_1 x_2$};
  \node[empty] (r1c2)  at (1.24,  -1.48) {$0$};
  \node[op]    (r1c3)  at (2.48,  -1.48) {$x_4 C_2$};
  \node[op]    (r1c4)  at (3.72,  -1.48) {$x_2 C_2$};
  \node[trip]  (r1c5)  at (4.96,  -1.48) {$x_8 C_4$};
  \node[op]    (r1c6)  at (6.20,  -1.48) {$x_6 C_4$};
  \node[op]    (r1c7)  at (7.44,  -1.48) {$x_4 C_4$};
  \node[op]    (r1c8)  at (8.68,  -1.48) {$x_8 C_6$};
  \node[empty] (r1c9)  at (9.92,  -1.48) {$0$};
  \node[op]    (r1c10) at (11.16, -1.48) {$x_8 x_9$};

  \node[anchor=east, font=\scriptsize, text=black!65] at (-0.68, -2.96) {$H^{(2)}$};
  \node[op]    (r2c1)  at (0.00,  -2.96) {$x_1 x_2$};
  \node[trip]  (r2c2)  at (1.24,  -2.96) {$x_6 C_2$};
  \node[op]    (r2c3)  at (2.48,  -2.96) {$x_4 C_2$};
  \node[op]    (r2c4)  at (3.72,  -2.96) {$x_2 C_2$};
  \node[trip]  (r2c5)  at (4.96,  -2.96) {$x_8 C_4$};
  \node[op]    (r2c6)  at (6.20,  -2.96) {$x_6 C_4$};
  \node[empty] (r2c7)  at (7.44,  -2.96) {$0$};
  \node[op]    (r2c8)  at (8.68,  -2.96) {$x_8 C_6$};
  \node[empty] (r2c9)  at (9.92,  -2.96) {$0$};
  \node[op]    (r2c10) at (11.16, -2.96) {$x_8 x_9$};

  \node[anchor=east, font=\scriptsize, text=black!65] at (-0.68, -4.44) {$H^{(3)}$};
  \node[op]    (r3c1)  at (0.00,  -4.44) {$x_1 x_2$};
  \node[trip]  (r3c2)  at (1.24,  -4.44) {$x_6 C_2$};
  \node[op]    (r3c3)  at (2.48,  -4.44) {$x_4 C_2$};
  \node[empty] (r3c4)  at (3.72,  -4.44) {$0$};
  \node[trip]  (r3c5)  at (4.96,  -4.44) {$x_8 C_4$};
  \node[op]    (r3c6)  at (6.20,  -4.44) {$x_6 C_4$};
  \node[empty] (r3c7)  at (7.44,  -4.44) {$0$};
  \node[op]    (r3c8)  at (8.68,  -4.44) {$x_8 C_6$};
  \node[empty] (r3c9)  at (9.92,  -4.44) {$0$};
  \node[op]    (r3c10) at (11.16, -4.44) {$x_8 x_9$};

  \node[anchor=east, font=\scriptsize, text=black!65] at (-0.68, -5.92) {$H^{(4)}$};
  \node[op]    (r4c1)  at (0.00,  -5.92) {$x_1 x_2$};
  \node[trip]  (r4c2)  at (1.24,  -5.92) {$x_6 C_2$};
  \node[empty] (r4c3)  at (2.48,  -5.92) {$0$};
  \node[op]    (r4c4)  at (3.72,  -5.92) {$x_2 C_2$};
  \node[trip]  (r4c5)  at (4.96,  -5.92) {$x_8 C_4$};
  \node[op]    (r4c6)  at (6.20,  -5.92) {$x_6 C_4$};
  \node[empty] (r4c7)  at (7.44,  -5.92) {$0$};
  \node[op]    (r4c8)  at (8.68,  -5.92) {$x_8 C_6$};
  \node[empty] (r4c9)  at (9.92,  -5.92) {$0$};
  \node[op]    (r4c10) at (11.16, -5.92) {$x_8 x_9$};

  \node[anchor=east, font=\scriptsize, text=black!65] at (-0.68, -7.40) {$H^{(5)}$};
  \node[op]    (r5c1)  at (0.00,  -7.40) {$x_1 x_2$};
  \node[empty] (r5c2)  at (1.24,  -7.40) {$0$};
  \node[op]    (r5c3)  at (2.48,  -7.40) {$x_4 C_2$};
  \node[op]    (r5c4)  at (3.72,  -7.40) {$x_2 C_2$};
  \node[trip]  (r5c5)  at (4.96,  -7.40) {$x_8 C_4$};
  \node[empty] (r5c6)  at (6.20,  -7.40) {$0$};
  \node[op]    (r5c7)  at (7.44,  -7.40) {$x_4 C_4$};
  \node[op]    (r5c8)  at (8.68,  -7.40) {$x_8 C_6$};
  \node[empty] (r5c9)  at (9.92,  -7.40) {$0$};
  \node[op]    (r5c10) at (11.16, -7.40) {$x_8 x_9$};

  \node[anchor=east, font=\scriptsize\bfseries, text=black!75] at (-0.68, -8.88) {$H'$};
  \node[op]    (r6c1)  at (0.00,  -8.88) {$x_1 x_2$};
  \node[empty] (r6c2)  at (1.24,  -8.88) {$0$};
  \node[op]    (r6c3)  at (2.48,  -8.88) {$x_4 C_2$};
  \node[op]    (r6c4)  at (3.72,  -8.88) {$x_2 C_2$};
  \node[empty] (r6c5)  at (4.96,  -8.88) {$0$};
  \node[op]    (r6c6)  at (6.20,  -8.88) {$x_6 C_4$};
  \node[op]    (r6c7)  at (7.44,  -8.88) {$x_4 C_4$};
  \node[empty] (r6c8)  at (8.68,  -8.88) {$0$};
  \node[op]    (r6c9)  at (9.92,  -8.88) {$x_6 C_6$};
  \node[op]    (r6c10) at (11.16, -8.88) {$x_8 x_9$};

  \node[gbox] at (-1.85, -0.74) {$\exp(\tfrac{\theta_6}{2} x_6 x_8)$};
  \node[gbox] at (-1.85, -2.22) {$\exp(\tfrac{\theta_4}{2} x_4 x_6)$};
  \node[gbox] at (-1.85, -3.70) {$\exp(\tfrac{\theta_2}{2} x_2 x_4)$};
  \node[qbox] at (-1.85, -5.18) {$\exp(\tfrac{\pi}{4} x_2 x_4)$};
  \node[qbox] at (-1.85, -6.66) {$\exp(\tfrac{\pi}{4} x_4 x_6)$};
  \node[qbox] at (-1.85, -8.14) {$\exp(\tfrac{\pi}{4} x_6 x_8)$};

  \draw[spec] (r0c1.south)  -- (r1c1.north);
  \draw[spec] (r0c3.south)  -- (r1c3.north);
  \draw[spec] (r0c4.south)  -- (r1c4.north);
  \draw[tact] (r0c6.south west) -- (r1c5.north east);
  \draw[dact] (r0c6.south)  -- (r1c6.north);
  \draw[spec] (r0c7.south)  -- (r1c7.north);
  \draw[dact] (r0c8.south)  -- (r1c8.north);
  \draw[dact] (r0c9.south west) -- (r1c8.north east);
  \draw[spec] (r0c10.south) -- (r1c10.north);

  \draw[spec] (r1c1.south)  -- (r2c1.north);
  \draw[tact] (r1c3.south west) -- (r2c2.north east);
  \draw[dact] (r1c3.south)  -- (r2c3.north);
  \draw[spec] (r1c4.south)  -- (r2c4.north);
  \draw[spec] (r1c5.south)  -- (r2c5.north);
  \draw[dact] (r1c6.south)  -- (r2c6.north);
  \draw[dact] (r1c7.south west) -- (r2c6.north east);
  \draw[spec] (r1c8.south)  -- (r2c8.north);
  \draw[spec] (r1c10.south) -- (r2c10.north);

  \draw[spec] (r2c1.south)  -- (r3c1.north);
  \draw[spec] (r2c2.south)  -- (r3c2.north);
  \draw[dact] (r2c3.south)  -- (r3c3.north);
  \draw[dact] (r2c4.south west) -- (r3c3.north east);
  \draw[spec] (r2c5.south)  -- (r3c5.north);
  \draw[spec] (r2c6.south)  -- (r3c6.north);
  \draw[spec] (r2c8.south)  -- (r3c8.north);
  \draw[spec] (r2c10.south) -- (r3c10.north);

  \draw[spec] (r3c1.south)  -- (r4c1.north);
  \draw[spec] (r3c2.south)  -- (r4c2.north);
  \draw[ract] (r3c3.south east) -- (r4c4.north west);
  \draw[spec] (r3c5.south)  -- (r4c5.north);
  \draw[spec] (r3c6.south)  -- (r4c6.north);
  \draw[spec] (r3c8.south)  -- (r4c8.north);
  \draw[spec] (r3c10.south) -- (r4c10.north);

  \draw[spec] (r4c1.south)  -- (r5c1.north);
  \draw[tact] (r4c2.south east) -- (r5c3.north west);
  \draw[spec] (r4c4.south)  -- (r5c4.north);
  \draw[spec] (r4c5.south)  -- (r5c5.north);
  \draw[ract] (r4c6.south east) -- (r5c7.north west);
  \draw[spec] (r4c8.south)  -- (r5c8.north);
  \draw[spec] (r4c10.south) -- (r5c10.north);

  \draw[spec] (r5c1.south)  -- (r6c1.north);
  \draw[spec] (r5c3.south)  -- (r6c3.north);
  \draw[spec] (r5c4.south)  -- (r6c4.north);
  \draw[tact] (r5c5.south east) -- (r6c6.north west);
  \draw[spec] (r5c7.south)  -- (r6c7.north);
  \draw[ract] (r5c8.south east) -- (r6c9.north west);
  \draw[spec] (r5c10.south) -- (r6c10.north);
\end{tikzpicture}
\caption{The same $M=8$ Sweep~1 evolution as in Figure~\ref{fig:ffd_m8_flow},
rewritten in the supersymmetry-type root variables $x_i$ and invariant
spectators $C_i = x_i x_{i+1} x_{i+2}$ (omitting scalar coefficients and signs,
so each box records only the operator support, e.g.\ $h_i = -x_{i+2} C_i$).
Because every gate $R_j(\theta) = \exp(\tfrac{\theta}{2} x_j x_{j+2})$ commutes
with $C_2, C_4, C_6$ and acts as a plane rotation on $(x_j, x_{j+2})$, every
active arrow in each step is read off directly by matching the two $x$-indices
of the gate on the left.}
\label{fig:ffd_m8_xflow}
\end{figure}
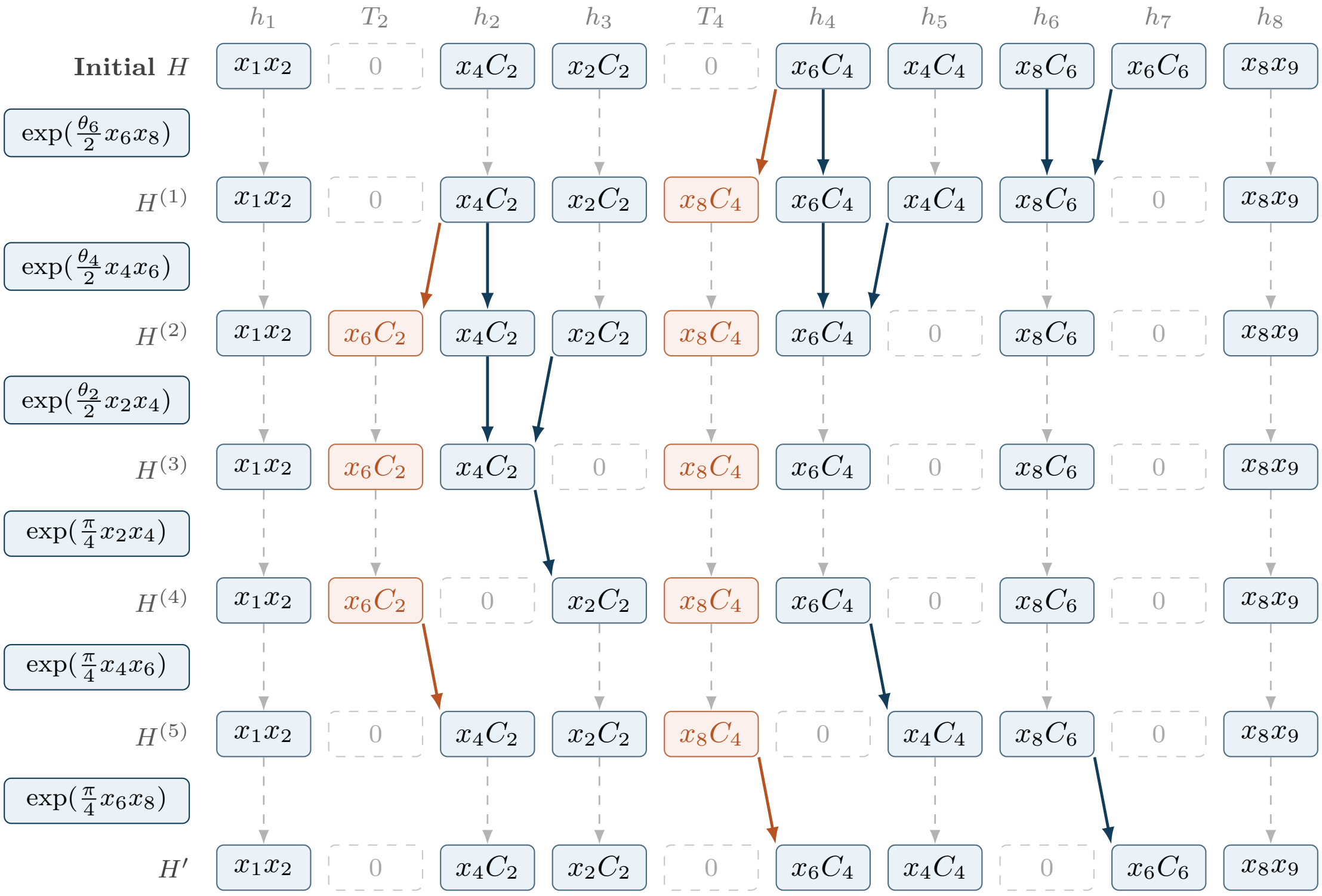

Figure~\ref{fig:ffd_m8_xflow} redraws Sweep~1 of the $M=8$ chain
(Figure~\ref{fig:ffd_m8_flow}) in these $(x_i, C_i)$ coordinates, making it
visually immediate which terms each rotation
$\exp(\tfrac{\theta}{2} x_j x_{j+2})$ mixes and which remain invariant. This
directly explains the operator-space bounds of Section~\ref{sec:ffd}: within a
single parity of indices, the composite factors $C_i$ act as invariant
spectators and every gate acts as a plane rotation in $\SO(d)$
($d = \lceil m/2\rceil$) on the $d$ same-parity Majorana operators
$\{x_j : 1\le j\le m,\; j\equiv m\pmod 2\}$. Consequently, \emph{any} sequence
of same-parity gates remains inside the $O(M^2)$-dimensional space
$\mathrm{span}\{x_j C_i : j\equiv i\pmod 2\}$, and the descending-and-returning
order of~\eqref{eq:ffd_xchain} restricts each $C_i$ to only three coordinates
$(x_i, x_{i+2}, x_{i+4})$, reducing the active operator subspace dimension to
$O(M)$.

\section{Spin-chain implementation, reduction to \texorpdfstring{$Z$}{Z} fields, and spectator qubits}\label{sec:ffd_phys}

Having completed the representation-independent algebraic diagonalization of
$H$ in Sections~\ref{sec:ffd}--\ref{sec:ffd_xview}, we now realize the circuit
and its output Hamiltonian on concrete spin-$1/2$ chains. Two standard
realizations of the open FFD algebra~\eqref{eq:ffd_alg} appear in the
literature: Fendley's realization on $M+2$ qubits~\cite{Fendley},
\begin{equation}\label{eq:ffd_spin}
 h_i = Z_i Z_{i+1} X_{i+2} \quad (1\le i\le M),\qquad
 h_i h_{i+1} = -\ii\, Z_i Y_{i+2} X_{i+3} \quad (1\le i\le M-1),
\end{equation}
and the $M$-qubit realization of Vernier and
Piroli~\cite[Eq.~(1)]{VP},
\begin{equation}\label{eq:aux_rep}
 h_j = Z_{j-2} Z_{j-1} X_j,\qquad Z_{-1} = Z_0 = \id
 \qquad (1\le j\le M),
\end{equation}
which is obtained from~\eqref{eq:ffd_spin} by restricting to the
$Z_1 = Z_2 = +1$ eigenspace (whose Pauli-$Z$ operators commute with every $h_i$
and otherwise contribute two trivial boundary spectator qubits) and shifting
qubit labels downward by two.

In~\eqref{eq:ffd_spin}, each elementary gate of our circuit takes the explicit
three-qubit Pauli-rotation form
\begin{equation}\label{eq:ffd_Rspin}
 R_i(\theta) = \exp\!\left(\frac{\theta}{2}\, h_i h_{i+1}\right)
 = \exp\!\left(-\frac{\ii\theta}{2}\, Z_i Y_{i+2} X_{i+3}\right) .
\end{equation}
Although $R_i(\theta)$ sits inside the four-qubit block $\{i,i+1,i+2,i+3\}$,
the overlapping factor $Z_{i+1}^2 = \id$ cancels in $h_i h_{i+1}$, leaving
qubit $i+1$ idle in the middle. (In the $M$-qubit
representation~\eqref{eq:aux_rep}, the same formula holds for every bulk gate
$i\ge 3$ after shifting qubit labels by two, while the boundary gates
$R_1(\theta)$ and, for $M\ge 3$, $R_2(\theta)$ each act on only two adjacent
qubits.) Each gate~\eqref{eq:ffd_Rspin} compiles into a
constant number of elementary two-qubit gates without ancillas---specifically,
three long-range or five nearest-neighbour two-qubit gates, or equivalently
four long-range (eight nearest-neighbour) $\mathrm{CNOT}$ gates plus one
single-qubit $Z$-rotation; we collect these explicit hardware-level
factorizations in Appendix~\ref{sec:ffd_phys_gates}. Because the algebraic
circuit $U$ of Section~\ref{sec:ffd} uses $O(M^2)$ gates $R_i(\theta)$, it
compiles directly into an ancilla-free physical quantum circuit of $O(M^2)$
two-qubit gates.

\paragraph{Constant-depth reduction to single-qubit $Z$ fields.}
Once the algebraic two-stage circuit $U$ of Section~\ref{sec:ffd} brings $H$
to the commuting form~\eqref{eq:ffd_final}, the output Hamiltonian in Fendley's
$(M+2)$-qubit representation~\eqref{eq:ffd_spin} reads explicitly
\begin{equation}\label{eq:ffd_Hspin_out}
 U H U^\dagger = \sum_{k=0}^{S-1} e_k\, h_{j_k}
 = \sum_{k=0}^{S-1} e_k\, Z_{j_k} Z_{j_k+1} X_{j_k+2},
 \qquad j_k = \ell + 3k,\qquad S = \left\lceil\frac{M}{3}\right\rceil,
\end{equation}
where $\ell = 2$ if $3\mid M$ and $\ell = 1$ otherwise. Each surviving
generator $h_{j_k}$ acts on the three-qubit block $\mathcal{B}_k = \{j_k, j_k+1, j_k+2\}$.
Because $j_{k+1} = j_k + 3$, the blocks $\mathcal{B}_0, \ldots, \mathcal{B}_{S-1}$ are
\emph{mutually disjoint}. On each block $\mathcal{B}_k$ independently, define the local
three-qubit Clifford unitary
\begin{equation}\label{eq:ffd_Fk}
 \mathcal{C}_k = \mathrm{CNOT}_{j_k+1\to j_k+2}\,\mathrm{CNOT}_{j_k\to j_k+1}\, H_{j_k+2} ,
\end{equation}
where $H_q$ is the Hadamard gate on qubit $q$ and $\mathrm{CNOT}_{a\to b}$ has
control $a$ and target $b$ (conjugating $Z_b \mapsto Z_a Z_b$ while fixing
$Z_a$). Tracking $h_{j_k} = Z_{j_k} Z_{j_k+1} X_{j_k+2}$ under conjugation by
the three factors of $\mathcal{C}_k$ in order gives
\[
 Z_{j_k} Z_{j_k+1} X_{j_k+2}
 \xrightarrow{H_{j_k+2}} Z_{j_k} Z_{j_k+1} Z_{j_k+2}
 \xrightarrow{\mathrm{CNOT}_{j_k\to j_k+1}} Z_{j_k+1} Z_{j_k+2}
 \xrightarrow{\mathrm{CNOT}_{j_k+1\to j_k+2}} Z_{j_k+2} ,
\]
where the two adjacent $\mathrm{CNOT}$ gates cancel $Z_{j_k}$ and $Z_{j_k+1}$
in turn via $Z^2 = \id$. Since the blocks $\mathcal{B}_k$ do not overlap, the product
$\mathcal{C} = \prod_{k=0}^{S-1} \mathcal{C}_k$ executes in parallel across all $S$ blocks in
constant circuit depth~$3$ (using $2S$ adjacent $\mathrm{CNOT}$ gates and $S$
Hadamard gates in total), reducing the Hamiltonian to non-interacting
single-qubit $Z$ fields:
\begin{equation}\label{eq:ffd_Zfinal}
 \mathcal{C} U H U^\dagger \mathcal{C}^\dagger
 = \sum_{k=0}^{S-1} e_k\, Z_{\ell + 3k + 2},
 \qquad \ell = \begin{cases} 2, & 3\mid M,\\ 1, & 3\nmid M . \end{cases}
\end{equation}
The same constant-depth-$3$ reduction works in Vernier and Piroli's
$M$-qubit representation~\eqref{eq:aux_rep}: for $k\ge 1$ the block
unitary $\mathcal{C}_k = \mathrm{CNOT}_{j_k-1\to j_k}\,\mathrm{CNOT}_{j_k-2\to j_k-1}\,H_{j_k}$
maps $h_{j_k} = Z_{j_k-2} Z_{j_k-1} X_{j_k} \mapsto Z_{j_k}$ on the disjoint
block $\{j_k-2, j_k-1, j_k\}$, while on the first block $k=0$ we simply omit
the absent left controls ($\mathcal{C}_0 = H_1$ if $\ell=1$, and
$\mathcal{C}_0 = \mathrm{CNOT}_{1\to 2}\, H_2$ if $\ell=2$), yielding
\begin{equation}\label{eq:ffd_Zfinal_min}
 \mathcal{C} U H U^\dagger \mathcal{C}^\dagger = \sum_{k=0}^{S-1} e_k\, Z_{\ell + 3k}
 \qquad \text{($M$-qubit representation~\eqref{eq:aux_rep}).}
\end{equation}

\paragraph{Spectator qubits, complete eigenbasis, and degeneracy structure.}
Equations~\eqref{eq:ffd_Zfinal}--\eqref{eq:ffd_Zfinal_min} display
the complete physical spectrum and Hilbert-space degeneracy of the spin chain.
In the diagonalized basis of $\mathcal{C} U H U^\dagger \mathcal{C}^\dagger$, only the $S$ qubits
carrying the $Z$ fields participate in the energy, contributing eigenvalues
$s_k = \pm 1$ and energies
\begin{equation}\label{eq:aux_counts}
 S = \left\lceil\frac{M}{3}\right\rceil,\qquad
 E_{\boldsymbol{s}} = \sum_{k=0}^{S-1} s_k e_k,\qquad s_k = \pm 1 .
\end{equation}
Every remaining qubit---$M-S$ qubits in the $M$-qubit
realization~\eqref{eq:aux_rep}, or $M+2-S$ qubits in Fendley's
realization~\eqref{eq:ffd_spin}---does not appear in
$\mathcal{C} U H U^\dagger \mathcal{C}^\dagger$ at all and acts as a completely free
\emph{spectator qubit}. Two immediate consequences follow:
\begin{enumerate}[label=\arabic*.,itemsep=2pt,topsep=6pt]
 \item \emph{Eigenstate preparation and real-time evolution.} Every
 computational basis state $|\boldsymbol{\sigma}\rangle$ is an exact eigenstate
 of $\mathcal{C} U H U^\dagger \mathcal{C}^\dagger$. Combining $U$ and $\mathcal{C}$ therefore gives an
 ancilla-free circuit of $O(M^2)$ two-qubit gates that directly prepares a
 complete orthonormal eigenbasis via~\eqref{eq:eigenstate_prep} and implements
 exact Trotter-free real-time evolution $e^{-\ii t H}$ in circuit depth
 independent of $t$ via~\eqref{eq:time_evol}.
 \item \emph{Direct resolution of the extensive degeneracy.} Because the $M-S$
 spectator qubits in~\eqref{eq:ffd_Zfinal_min} decouple completely from the
 Hamiltonian, every energy sector automatically has degeneracy at least
 $2^{M-S}$ (with equality for generic couplings). For every spectator site $r$,
 the single-qubit Pauli operators $X_r, Y_r, Z_r$ commute with
 $\mathcal{C} U H U^\dagger \mathcal{C}^\dagger$. Pulling them back to the original basis yields
 $M-S$ mutually commuting binary symmetry operators $U^\dagger \mathcal{C}^\dagger Z_r \mathcal{C} U$
 that completely resolve the $2^{M-S}$-fold
 multiplet,\footnote{For simplicity we assume here that the
 physical energies $E_{\boldsymbol{s}}$ are nondegenerate across distinct sign
 patterns $\boldsymbol{s}$ (as holds for generic couplings).} together with $M-S$
 commuting pairs of Pauli ladder operators
 $U^\dagger \mathcal{C}^\dagger (X_r \pm \ii Y_r) \mathcal{C} U / 2$ acting purely within each
 fixed-energy sector.
\end{enumerate}

The spectator-qubit symmetries obtained from $\mathcal{C} U$ resolve the $2^{M-S}$-fold
degeneracy in a basis tied to our specific diagonalizing circuit. A natural
question is how this circuit relates to the \emph{canonical} conserved symmetry
charges and auxiliary free fermions identified in the open FFD chain by
Fendley~\cite{Fendley} and Vernier and Piroli~\cite{VP}. In
Section~\ref{sec:aux}, we show that the same Stage~1 unitary of
Theorem~\ref{thm:ffd_sweep} decouples those canonical first-order
and bilinear auxiliary charges as well, allowing $H$ and the Hermitian
bilinear auxiliary charge to be diagonalized simultaneously by the same
elementary gate family.

\section{Separation of variables}\label{sec:aux}

Fendley~\cite[Secs.~4.1 and~4.3]{Fendley} constructed two separately conserved
bilinear charges from the supersymmetry-type root generators $x_j$ of
Section~\ref{sec:ffd_xview}, and Vernier and Piroli~\cite[Secs.~3--5]{VP}
showed that selecting the hierarchy compatible with the physical right-edge
operator $\chi = Z_M$ in the $M$-qubit realization~\eqref{eq:aux_rep} yields
\begin{equation}\label{eq:aux_q}
 q = \left\lfloor\frac{M+2}{6}\right\rfloor = \left\lfloor\frac{S}{2}\right\rfloor
\end{equation}
canonical auxiliary complex fermions acting inside each fixed-energy multiplet.
Here we show that the \emph{exact same} Stage~1 unitary $U_1$ of
Theorem~\ref{thm:ffd_sweep} performs an exact separation of variables between
$H$ and the corresponding first-order and bilinear auxiliary
charges (constructed in Subsection~\ref{sec:aux_charges}), mapping $H$ and the
Hermitian bilinear auxiliary charge onto two mutually commuting quadratic
Majorana chains. As an immediate consequence, independent
Stage~2 rotations built from the same elementary gate family $R_i(\theta)$
diagonalize both sectors simultaneously in $O(M^2)$ gates.

Throughout this section we work in the $M$-qubit
representation~\eqref{eq:aux_rep} with $M\ge 2$ and nonzero real couplings
$b_j\ne 0$ (required by the weighted root normalization below). Absorbing the
signs of $b_j$ into $h_j$ (which in~\eqref{eq:aux_rep} is realized by
conjugation with $Z_j$ and shifts only the signs of the rotation angles), we
take $b_j > 0$.

\subsection{Edge operators and \texorpdfstring{auxiliary charges}{auxiliary charges}}\label{sec:aux_charges}

Constructing both the physical fermionic ladder operators and the
supersymmetry-type root generators $x_j$ inside the $M$-qubit
realization~\eqref{eq:aux_rep} requires two commuting edge operators, one at
each end of the chain:
\begin{equation}\label{eq:aux_edges}
 \chi = Z_M,\qquad \chi' = Z_2 .
\end{equation}
Conjugation by the right-edge operator $\chi$ flips only $h_M$ (anchoring the
physical fermionic modes below), whereas the left-edge operator $\chi'$,
introduced in this $M$-qubit realization by Vernier and Piroli~\cite{VP}, flips
only $h_2$. Comparing with the abstract seed condition~\eqref{eq:ffd_xseed}, we
see that $x_1 = \chi'$ realizes the root generators $x_1,\ldots,x_{M+1}$ of
Section~\ref{sec:ffd_xview} directly on the $M$ qubits of~\eqref{eq:aux_rep}.
Defining weighted root variables
\begin{equation}\label{eq:aux_xy}
 y_j = a_j x_j,\qquad a_j a_{j+1} = b_j,\qquad a_{M+1} = 1,
 \qquad\text{so that}\qquad b_j h_j = y_j y_{j+1},
\end{equation}
the backward recursion from $a_{M+1}=1$ fixes the parity rescaling freedom.
From~\eqref{eq:ffd_xlaw}--\eqref{eq:ffd_xhK}, the commutation of $x_j$ with any
generator $h_k = x_k x_{k+1}$ is
\begin{equation}\label{eq:aux_exceptions}
 \{x_j, h_k\} = 0 \quad\text{for } k = j-2,\ j+1,\qquad
 [x_j, h_k] = 0 \quad\text{otherwise}
\end{equation}
(omitting out-of-range indices). Every even word in the $x_j$ lies in the
original algebra $\mathcal{A}(P_M^2)$, while only odd strings require $\chi'$.

Following~\cite{VP}, we sum $y_j$ over $1,\ldots,M+1$ by parity:
\begin{equation}\label{eq:aux_EO}
 E = \sum_{j\ {\rm even}} y_j,\qquad O = \sum_{j\ {\rm odd}} y_j .
\end{equation}
Since distinct roots of the same parity anticommute while in $\{E,O\}/2$ only
adjacent pairs survive, we obtain the supersymmetry-type relations
\begin{equation}\label{eq:aux_susy}
 E^2 = \sum_{j\ {\rm even}} a_j^2\,\id,\qquad
 O^2 = \sum_{j\ {\rm odd}} a_j^2\,\id,\qquad
 \tfrac{1}{2}\{E,O\} = H,\qquad [H,E] = [H,O] = 0 .
\end{equation}
In the commutator $[E,O]/2$, adjacent pairs cancel and the remaining
opposite-parity pairs split by the parity of their last letter into two
separately conserved anti-Hermitian bilinears~\cite[Eqs.~(4.15)--(4.16)]{Fendley}:
\begin{equation}\label{eq:aux_two}
 E^{(2)} = \sum_{\substack{1\le i<j\le M+1\\ i\ {\rm odd},\ j\ {\rm even}\\ j-i\ge 3}} y_i y_j,\qquad
 O^{(2)} = \sum_{\substack{1\le i<j\le M+1\\ i\ {\rm even},\ j\ {\rm odd}\\ j-i\ge 3}} y_i y_j,\qquad
 \tfrac{1}{2}[E,O] = O^{(2)} - E^{(2)} .
\end{equation}
Both families commute with $H$, while in~\eqref{eq:aux_xy} the right-edge
operator $\chi = Z_M$ satisfies
\begin{equation}\label{eq:aux_edge}
 [\chi, y_j] = 0 \quad (j\le M),\qquad \{\chi, y_{M+1}\} = 0 .
\end{equation}
As shown in~\cite{Fendley,VP}, compatibility with the physical fermionic modes
anchored at $\chi$ selects the hierarchy commuting with $\chi$, i.e.\ omitting
$y_{M+1}$. To treat both parities of $M$ uniformly, we introduce
for any prefix ending at root $m$ the notation
\begin{equation}\label{eq:aux_FJ}
 F_m = \sum_{\substack{1\le j\le m\\ j\equiv m\pmod 2}} y_j,\qquad
 J_m = \sum_{\substack{1\le j\le m\\ j\equiv m\pmod 2}}\;
       \sum_{\substack{i=j-3,j-5,\ldots\\ i\ge 1}} y_i y_j
\end{equation}
(empty sums vanish), and write $F = F_M$, $J = J_M$ for the
$\chi$-commuting pair
(namely $(E, E^{(2)})$ for even $M$ and $(O, O^{(2)})$ for odd $M$). Thus $J$
is a nonlocal sum of weighted strings of $3,5,7,\ldots$ consecutive generators
in $h_1,\ldots,h_{M-1}$, and $\ii J$ is the corresponding Hermitian conserved
observable. (The complementary bilinear $J_{M+1}$ does not commute with $J$ for
general couplings starting at $M=6$, so only one hierarchy can be diagonalized
at a time.)

\subsection{Separation of variables by Stage 1 and simultaneous diagonalization}\label{sec:aux_simult}

Let $W_m$ denote the single Stage~1 sweep of Theorem~\ref{thm:ffd_sweep} on
prefix length $m$ (with $W_1 = W_2 = \id$). Iterating over all Stage~1 prefixes
$m_a = M - 3(a-1)$ ($1\le a\le S$) gives the full Stage~1 unitary
\begin{equation}\label{eq:aux_U1}
 U_1 = W_{m_S}\cdots W_{m_2} W_{m_1},\qquad
 \widehat X = U_1 X U_1^\dagger,\qquad
 \eta_a = x_{m_a} \quad (1\le a\le S) .
\end{equation}
To anchor the physical Majoranas at the right edge $\chi = Z_M$, we order the
$L = M - \lfloor M/3\rfloor$ surviving physical generators from \emph{right to
left} and denote them by $\bar p_j$ (distinguishing them from the left-to-right
ordering $p_a$ of Subsection~\ref{sec:ffd_stage2}; for even $L$ this reversal
shifts the Stage~2 output from $h_{\ell+3k}$ in~\eqref{eq:ffd_final} to the
right-anchored generators $h_{M-3(a-1)}$ in~\eqref{eq:aux_outH} below):
\begin{equation}\label{eq:aux_p}
 \bar p_{2a-1} = h_{m_a},\qquad \bar p_{2a} = h_{m_a - 1}\quad (m_a \ge 2),\qquad
 L = M - \lfloor M/3\rfloor .
\end{equation}
The central structural result of this section is that the same unitary $U_1$
separates $H$ completely from $F$ and $J$:

\begin{theorem}[Separation of variables by Stage 1]\label{thm:aux_paths}
For the open FFD chain with positive couplings in~\eqref{eq:aux_xy}, there
exist strictly positive constants $\kappa^{[1]},\ldots,\kappa^{[S]}$ (determined
explicitly by the recursive root-weight norms~\eqref{eq:aux_tails}--\eqref{eq:aux_aprime}
in Appendix~\ref{sec:aux_proof}) such that the Stage~1 unitary $U_1$
of~\eqref{eq:aux_U1} satisfies
\begin{align}
 \widehat H &= \sum_{j=1}^L \rho_j \bar p_j,\qquad
 \widehat\chi = \chi,\qquad
 \widehat F = \kappa^{[1]}\eta_1, \label{eq:aux_jointH}\\
 \widehat J &= \sum_{a=1}^{S-1} \lambda_a \eta_{a+1}\eta_a,\qquad
 \lambda_a = \frac{\kappa^{[a+1]}}{\kappa^{[a]}} > 0 , \label{eq:aux_jointJ}
\end{align}
where $\rho_j > 0$ are the surviving couplings from~\eqref{eq:ffd_update} and
the $\bar p_j$ anticommute precisely at distance $1$ along the retained list.
Moreover, the auxiliary letters obey
\begin{equation}\label{eq:aux_commute}
 \{\eta_a, \eta_b\} = 2\delta_{ab}\,\id,\qquad
 [\eta_a, \bar p_j] = 0,\qquad [\eta_a, \chi] = 0
 \qquad\text{for all } a, b, j .
\end{equation}
\end{theorem}

The proof of Theorem~\ref{thm:aux_paths} is deferred to
Appendix~\ref{sec:aux_proof}, where we compute the orthogonal action of a
single Stage~1 sweep on the root variables and track $F_m$ and $J_m$
recursively. Conceptually, the decoupling in~\eqref{eq:aux_commute} has a
simple geometric origin: by~\eqref{eq:aux_exceptions}, the only generators
anticommuting with $\eta_a = x_{m_a}$ are $h_{m_a-2}$ and $h_{m_a+1}$, and
these are precisely the generators eliminated by Stage~1. Anchoring the
physical Majoranas at the right edge by $d_0 = \chi$,
$d_j = -\ii\, d_{j-1} \bar p_j$ ($1\le j\le L$) then converts the Stage~1 output
into \emph{two mutually commuting quadratic Majorana chains}:
\begin{equation}\label{eq:aux_twoquad}
 \widehat H = \ii \sum_{j=1}^L \rho_j d_{j-1} d_j,\qquad
 \ii\widehat J = \ii \sum_{a=1}^{S-1} \lambda_a \eta_{a+1}\eta_a,\qquad
 [d_j, \eta_a] = 0 .
\end{equation}
Thus Stage~1 untangles the original nonlocal charge $J$ from the Hamiltonian
and isolates it onto an independent Jordan--Wigner path $\eta_1,\ldots,\eta_S$,
with the first-order charge $F$ collapsed onto its endpoint $\eta_1$.

\paragraph{Simultaneous Stage 2 diagonalization.}
Once Stage~1 brings $H$ and $\ii J$ into the decoupled quadratic
form~\eqref{eq:aux_twoquad}, simultaneous diagonalization follows
by applying independent orthogonal Majorana rotations $V_{\rm p}$ and $V_{\rm a}$
to the commuting chains $\{d_j\}$ and $\{\eta_a\}$. On the auxiliary path,
proper orthogonal rotations on the even and odd $\eta$-sublattices bring
$\ii\widehat J$ to $q = \lfloor S/2\rfloor$ disjoint pairs
$\sum_{a=1}^q \nu_a\,\ii\eta_{2a}\eta_{2a-1}$ with simple positive
frequencies $\nu_a > 0$, directly diagonalizing $\ii J$ inside
each physical energy multiplet without explicitly constructing the
auxiliary fermionic ladder operators of~\cite{VP}. Remarkably, $V_{\rm a}$ can also be
synthesized from the same elementary gate family $R_k(\theta)$:
its adjacent sublattice generators are $\eta_a\eta_{a+2} = \pm x_i x_{i+6}$,
each factoring into five original gates via the constant-cost bridge
\begin{equation}\label{eq:aux_bridge}
 \Pi_i = R_i(\pi/2)\,R_{i+2}(\pi/2),\qquad
 \exp\!\left(\frac{\theta}{2} x_i x_{i+6}\right)
 = \Pi_i\, R_{i+4}(\theta)\, \Pi_i^\dagger ,
\end{equation}
because $\Pi_i$ shifts $x_{i+4}\mapsto x_{i+2}\mapsto x_i$ while fixing
$x_{i+6}$. Independently, the physical Stage~2 unitary $V_{\rm p}$ (built from
direct gates $R_k(\theta)$ and three-gate bridges~\eqref{eq:ffd_bridge})
commutes with every $\eta_a$ and hence with $V_{\rm a}$.

\begin{theorem}[Complete separation of variables]\label{thm:aux_diagonal}
With the positive-coupling convention above, the single unitary
$U = V_{\rm p} V_{\rm a} U_1$ built from $O(M^2)$ elementary gates
$R_i(\theta)$ satisfies
\begin{align}
 U H U^\dagger &= \sum_{a=1}^S \varepsilon_a\, h_{M-3(a-1)}, \label{eq:aux_outH}\\
 U(\ii J)U^\dagger &= \sum_{a=1}^q \nu_a\,\ii h_{j_a} h_{j_a+1} h_{j_a+2},
 \qquad j_a = M - 6a + 3 . \label{eq:aux_outJ}
\end{align}
All $S+q$ displayed observables are pairwise commuting Hermitian involutions
in $\mathcal{A}(P_M^2)$, and in the $M$-qubit representation~\eqref{eq:aux_rep}
their $S+q$ binary signs are mutually independent, so fixing all
$S+q$ joint signs leaves a $2^{M-S-q}$-dimensional common eigenspace in each
sector.
\end{theorem}

\begin{proof}
Proper orthogonal rotations on $\{d_j\}$ and $\{\eta_a\}$ bring $\widehat H$
and $\ii\widehat J$ to~\eqref{eq:aux_outH}--\eqref{eq:aux_outJ} using
$\ii d_{2a-2} d_{2a-1} = \bar p_{2a-1} = h_{M-3(a-1)}$ and the telescoping identity
$\eta_{2a}\eta_{2a-1} = x_{j_a} x_{j_a+3} = h_{j_a} h_{j_a+1} h_{j_a+2}$
from Section~\ref{sec:ffd_xview}. Because every coupling
$\rho_j > 0$ and $\lambda_a > 0$ in~\eqref{eq:aux_twoquad} is strictly
positive, the bidiagonal coupling matrices $B_{\rm p}$ (for $\{d_j\}$) and
$B_{\rm a}$ (for $\{\eta_a\}$) have strictly positive main diagonals
($\rho_{2a-1} > 0$ and $\lambda_{2a-1} > 0$, hence positive determinant
whenever square), so proper orthogonal rotations in $\SO\times\SO$ yield
strictly positive singular values $\varepsilon_a > 0$ and $\nu_a > 0$.
Moreover, the corresponding symmetric tridiagonal Jacobi matrices
$B_{\rm p}^T B_{\rm p}$ and $B_{\rm a} B_{\rm a}^T$ have strictly nonzero
off-diagonal entries ($-\rho_{2k}\rho_{2k+1}$ and $-\lambda_{2a}\lambda_{2a+1}$),
ensuring that all $\varepsilon_a$ and $\nu_a$ are simple. Mutual commutation follows
from~\eqref{eq:aux_commute} and disjoint Majorana pairs. Multiplicative
independence in the $M$-qubit representation~\eqref{eq:aux_rep} follows because
that representation is faithful (each generator $h_j$ carries a unique $X_j$
coordinate) and each triple contains a unique middle generator $h_{j_a+1}$
absent from all other observables while the remaining single generators have
distinct indices; as $S+q$ independent commuting Hermitian Pauli
strings on $M$ qubits, they partition the $2^M$-dimensional Hilbert space into
$2^{S+q}$ equal joint eigenspaces of dimension $2^{M-S-q}$. Counting gates, Stage~1 uses $O(M^2)$ gates $R_i$, and
diagonalizing the two paths of lengths $L+1$ and $S$ via~\eqref{eq:ffd_bridge}
and~\eqref{eq:aux_bridge} adds $O(M^2)$ gates $R_i$.
\end{proof}

Together with Appendix~\ref{sec:ffd_phys_gates}, Theorem~\ref{thm:aux_diagonal}
yields an ancilla-free $O(M^2)$ two-qubit circuit (and $O(M^2)$
single-generator pulses via~\eqref{eq:edge_factor}) for the simultaneous
diagonalization of $H$ and $\ii J$, with all circuit gates lying inside
$\mathcal{A}(P_M^2)$.

As shown by Vernier and Piroli~\cite{VP}, in
the $M$-qubit representation~\eqref{eq:aux_rep} the remaining extensive
degeneracy of dimension $2^{M-S-q}$ within each joint eigenspace originates
from the commuting algebra generated by the spatially reflected FFD operators
$\widetilde h_j = X_j Z_{j+1} Z_{j+2}$ ($1\le j < M$, with
$Z_{M+1}=Z_{M+2}=\id$, which commute with all $h_i$ and with $\chi$ and are
therefore left invariant by the entire circuit $U$), up to at most an $O(1)$
residual degeneracy (specifically a single factor of $2$ when
$M\equiv 3\pmod 6$). We do not investigate the further resolution of this
residual degeneracy here.

\section{Discussion and outlook}\label{sec:discussion}

We have constructed a complete, representation-independent quantum circuit
solution for Fendley's open free-fermions-in-disguise chain ($G=P_M^2$) with
arbitrary real couplings. Using only the adjacent edge-product gates
$R_j(\theta)=\exp(\tfrac{\theta}{2} h_j h_{j+1})$ inside $\mathcal{A}(P_M^2)$,
Stage~1 eliminates every third generator in $M^2/6 + O(M)$ gates while staying
inside a linear-size word subspace---in sharp contrast to the exponential word
growth from the same gate family---and Stage~2
diagonalizes the surviving path in $O(M^2)$ gates into $S=\lceil M/3\rceil$
commuting generators (Sections~\ref{sec:ffd} and~\ref{sec:ffd_xview}).

This two-stage reduction also serves as a self-contained
alternative solution of the open FFD model---proving free-fermion solvability
and reducing the single-particle energies to a bidiagonal singular-value
problem without invoking transfer matrices---while simultaneously preserving
Fendley's transfer polynomial and conjugating the commuting
transfer matrix $T_M(u)$ covariantly through each Stage~1 sweep onto the
intermediate Jordan--Wigner path
(Subsection~\ref{sec:ffd_transfer}).

On physical spin-$1/2$ chains, each gate $R_j(\theta)$ compiles into a constant
number of two-qubit gates (Appendix~\ref{sec:ffd_phys_gates}), and a
constant-depth-$3$ local Clifford layer reduces the commuting output
Hamiltonian directly to $S$ single-qubit $Z$ fields
(Section~\ref{sec:ffd_phys}). This leaves all remaining qubits ($M-S$ in the
$M$-qubit realization) as free spectator qubits that exhibit the
$2^{M-S}$-fold degeneracy, prepares a complete orthonormal basis of exact
non-Gaussian eigenstates, and implements exact Trotter-free real-time evolution
$e^{-\ii t H}$ in circuit depth independent of $t$.

Moreover, the same Stage~1 unitary $U_1$ decouples the canonical
auxiliary fermionic symmetry sector of Fendley~\cite{Fendley} and Vernier and
Piroli~\cite{VP}: for nonzero couplings, $U_1$ collapses the first-order charge
$F$ onto a single endpoint Majorana and maps the nonlocal bilinear charge $J$
onto an auxiliary Majorana path commuting bond by bond with every surviving
physical generator and with the right boundary $\chi = Z_M$
(Theorem~\ref{thm:aux_paths}). Independent Stage~2 rotations built from the
same gates $R_j(\theta)$ simultaneously diagonalize $H$ and $\ii J$ in $O(M^2)$
gates into $S+q$ pairwise commuting involutory words
(Theorem~\ref{thm:aux_diagonal}).

Throughout this work we considered arbitrary real couplings
$b_1,\ldots,b_M$, determining the Stage~1 rotation angles recursively
from~\eqref{eq:ffd_angles}--\eqref{eq:ffd_update}. In the homogeneous case
$b_1=\cdots=b_M=1$, the rotation angles can be determined in closed form;
however, we do not pursue this analytic problem here.

A natural next step is to investigate how far the algebraic diagonalization
mechanism developed here extends beyond Fendley's open chain $P_M^2$ to general
even-hole-free claw-free ($\ecf$) frustration graphs. We will present a
systematic analysis of this general-graph problem in a companion
paper~\cite{Companion}.

\appendix
\section{Direct Majorana representations for small chains (\texorpdfstring{$M=2,3,4,5$}{M=2,3,4,5})}\label{sec:small_M}

For completeness, we collect in this appendix the direct analysis of the
shortest open FFD chains $P_M^2$ with $M=2,3,4,5$. In all four cases, the
frustration graph $P_M^2$ is a line graph $L(R)$ of a small root graph $R$:
for $M=2,3$ the root graph is an acyclic star $K_{1,M}$ and the generators
themselves already form mutually anticommuting Majorana operators, while for
$M=4,5$ the root graph contains a triangle $\{2,3,4\}$, so the generators
admit a direct representation as quadratic Majorana bilinears
$h_j = \ii\gamma_{a(j)}\gamma_{b(j)}$ up to a central cycle sign
$C = \ii h_2 h_3 h_4$, which we handle explicitly below. Consequently, for $M\le 5$ the
Hamiltonian~\eqref{eq:ffd_H} can still be diagonalized directly within the
quadratic Majorana framework (for $M=4,5$, either inside each
$C=\pm 1$ sector by orthogonal Majorana rotations or simultaneously across both
sectors using $C$-controlled rotations) without running the general Stage~1
sweep of Section~\ref{sec:ffd}, whereas $M=6$ is the first chain where $P_M^2$
fails to be a line graph.

Importantly, this central-cycle complication arises here only
because we represent the original cyclic root graphs of $P_4^2$ and $P_5^2$
directly, without first reducing to a path. It does not occur in the main
construction of Sections~\ref{sec:ffd}--\ref{sec:aux}, where Stage~1
transforms the Hamiltonian onto a simple chordless path $P_L$. Because the root
graph of $P_L$ is itself an acyclic path, the reduced path algebra admits a
strictly faithful, sign-free Majorana bilinear representation.

\subsection{The cases \texorpdfstring{$M=2$}{M=2} and \texorpdfstring{$M=3$}{M=3}}\label{sec:small_M23}

For $M=2$ and $M=3$, every pair of distinct generators anticommutes
($P_2^2 = K_2$, $P_3^2 = K_3$), so $\{h_j, h_k\} = 2\delta_{jk}\,\id$. The
generators $h_1,\ldots,h_M$ are therefore already mutually anticommuting
Majorana operators, and $H = \sum_{j=1}^M b_j h_j$ is simply a linear
combination of $M$ Majorana modes. (Adjoining one extra anticommuting Majorana
$\gamma_0$ also writes them as bilinears $h_j = \ii\gamma_0\gamma_j$,
corresponding to the star root graph $R = K_{1,M}$.)

Consequently, $H$ can be rotated directly onto a single Majorana mode of
amplitude $r = \sqrt{\sum_{j=1}^M b_j^2}$ using $M-1$ elementary planar
rotations $R_j(\theta) = \exp(\tfrac{\theta}{2} h_j h_{j+1})$:
\begin{itemize}[itemsep=2pt]
 \item At $M=2$, a single rotation $R_1(\theta_1)$ in the $(h_1,h_2)$ plane
 maps $b_1 h_1 + b_2 h_2 \mapsto \sqrt{b_1^2+b_2^2}\, h_1$.
 \item At $M=3$, $h_1$ anticommutes with both $h_2$ and $h_3$ and hence
 commutes with $h_2 h_3$. Thus $R_2(\theta_2)$ fixes $h_1$ and rotates
 $b_2 h_2 + b_3 h_3 \mapsto \sqrt{b_2^2+b_3^2}\, h_2$, after which
 $R_1(\theta_1)$ rotates the remaining two terms onto
 $\sqrt{b_1^2+b_2^2+b_3^2}\, h_1$.
\end{itemize}

\subsection{The case \texorpdfstring{$M=4$}{M=4}}\label{sec:small_M4}

At $M=4$, all pairs of generators anticommute except $(h_1, h_4)$, which
commute ($P_4^2 = K_4 - e$). Introducing four mutually anticommuting Majorana
operators $\gamma_1,\gamma_2,\gamma_3,\gamma_4$ ($\{\gamma_a,\gamma_b\}=2\delta_{ab}\id$)
and the central Hermitian involution $C = \ii h_2 h_3 h_4 \in \mathcal{A}(P_4^2)$
($C^2=\id$, commuting with all $h_j$), the algebra~\eqref{eq:ffd_alg} is
realized as quadratic Majorana bilinears:
\begin{equation}\label{eq:small_M4}
 h_1 = \ii\gamma_1\gamma_2,\qquad
 h_2 = \ii\gamma_2\gamma_3,\qquad
 h_3 = C\,(\ii\gamma_2\gamma_4),\qquad
 h_4 = \ii\gamma_3\gamma_4,
\end{equation}
corresponding to the four-vertex root graph $R$ consisting of the triangle
$\{2,3,4\}$ with one pendant edge $\{1,2\}$. Because the total parity
$P_4 = -\gamma_1\gamma_2\gamma_3\gamma_4 = h_1 h_4$ commutes with all $h_j$
and anticommutes with every $\gamma_a$, realizing the individual $\gamma_a$
requires adjoining one odd operator (e.g.\ $\gamma_1$ anticommuting only with
$h_1$). However, every $\SO(4)$ rotation generator $\gamma_a\gamma_b$ ($a<b$)
is simply a contiguous product of $h_1, h_2, h_4$, and hence lies purely inside
$\mathcal{A}(P_4^2)$, together with the $C$-controlled generators
$C\,\gamma_a\gamma_b$. Thus $H$ is diagonalized directly inside
$\mathcal{A}(P_4^2)$ into $e_1 h_1 + e_2 h_4$ by orthogonal Majorana rotations
(acting on each $C=\pm 1$ sector, or simultaneously across both sectors using
$C$-controlled rotations such as
$R_2(\theta) = \exp(\tfrac{\theta}{2} h_2 h_3) = \exp(\tfrac{\theta}{2} C\gamma_3\gamma_4)$,
which already eliminates $h_3$ in a single gate while fixing $h_1$ and $h_4$).

\subsection{The case \texorpdfstring{$M=5$}{M=5}}\label{sec:small_M5}

At $M=5$, the commuting pairs are $(h_1, h_4)$, $(h_1, h_5)$, and $(h_2, h_5)$,
while all remaining seven pairs anticommute. Extending~\eqref{eq:small_M4} by a
fifth Majorana operator $\gamma_5$ (still with central $C = \ii h_2 h_3 h_4$)
gives the quadratic bilinear representation
\begin{equation}\label{eq:small_M5}
 h_1 = \ii\gamma_1\gamma_2,\qquad
 h_2 = \ii\gamma_2\gamma_3,\qquad
 h_3 = C\,(\ii\gamma_2\gamma_4),\qquad
 h_4 = \ii\gamma_3\gamma_4,\qquad
 h_5 = \ii\gamma_4\gamma_5,
\end{equation}
whose root graph $R$ is the five-vertex bull graph (the triangle $\{2,3,4\}$
with pendant edges $\{1,2\}$ and $\{4,5\}$). Because the number of Majorana
modes is odd, even the individual $\gamma_a$ lie directly inside
$\mathcal{A}(P_5^2)$ with no extra operator:
\[
 \gamma_1 = h_2 h_5,\qquad
 \gamma_2 = \ii h_1 h_2 h_5,\qquad
 \gamma_3 = h_1 h_5,\qquad
 \gamma_4 = \ii h_1 h_4 h_5,\qquad
 \gamma_5 = h_1 h_4 .
\]
As at $M=4$, every $\SO(5)$ rotation generator $\gamma_a\gamma_b$ ($a<b$) is a
contiguous product of $h_1, h_2, h_4, h_5$ inside $\mathcal{A}(P_5^2)$,
and combining $\SO(5)$ rotations with $C$-controlled rotations such
as $R_3(\theta) = \exp(\tfrac{\theta}{2} h_3 h_4)
= \exp(\tfrac{\theta}{2} C\gamma_2\gamma_3)$ handles both $C=\pm 1$ sectors
simultaneously (unlike at $M=4$, $R_3(\theta)$ alone also rotates $h_1$ into
$-C\,\ii\gamma_1\gamma_3$, so removing $h_3$ across both sectors requires a
coordinated sequence such as the Stage~1 sweep of
Subsection~\ref{sec:ffd_examples}). Thus, although the general Stage~1 sweep
of Section~\ref{sec:ffd} applies cleanly to $M=5$ (and was demonstrated in
Subsection~\ref{sec:ffd_examples} as the simplest showcase of the general
mechanism), the $M=5$ chain can still be solved directly within the quadratic
Majorana framework.

By contrast, no such bilinear representation exists for $M\ge 6$. Because the
bull graph is the unique connected root graph of $P_5^2$ (by Whitney's
line-graph isomorphism theorem), any edge representing $h_6$ that commutes with
$h_1, h_2, h_3$ would have to be disjoint from the union of their endpoints
$\{1,2\}\cup\{2,3\}\cup\{2,4\} = \{1,2,3,4\}$, and would therefore also be
disjoint from $h_4 = \{3,4\}$, contradicting $\{h_4, h_6\} = 0$. Hence $P_6^2$
is the smallest open FFD frustration graph that is not a line graph, and from
$M=6$ onward a genuine non-bilinear reduction such as Stage~1 of
Section~\ref{sec:ffd} is required.

\section{\texorpdfstring{Proof of transfer-matrix covariance under Stage~1}{Proof of transfer-matrix covariance under Stage 1}}\label{sec:transfer_proof}

In this appendix we give the representation-independent algebraic
proof of Theorem~\ref{thm:ffd_transfer} inside $\mathcal{A}(P_M^2)$, valid for
arbitrary real couplings $b\in\mathbb{R}^M$ (including vanishing couplings and
zero pivots).

\begin{proof}[Proof of Theorem~\ref{thm:ffd_transfer}]
Consider a single Stage~1 sweep $V$ of Theorem~\ref{thm:ffd_sweep} on active
prefix length $m$ ($3\le m\le M$, with $b_{m+1}=0$), acting on the selected
pairs $P_i = \{i,i+1\}$ ($i=m-2,m-4,\ldots>0$) and producing the updated
couplings $b'$ of~\eqref{eq:ffd_update}. We first prove
$V\,T_M(u;b)\,V^\dagger = T_M(u;b')$.

Since $b_{m+1}=b'_{m+1}=0$, only independent sets $I\in\mathcal{I}(P_M^2)$ with
$m+1\notin I$ contribute to either transfer matrix. Group these independent
sets according to their subset $I_{\rm spec}$ of unpaired vertices (drawn from
$\{m\}$, $\{1\}$ when $m$ is even, and $\{j\ge m+2\}$) and the subset
$A\subseteq\{m-2,m-4,\ldots\}$ of visited sweep pairs (each $P_i$ contributes
at most one vertex, as $i$ and $i+1$ are adjacent). Every unpaired vertex in
$\{m\}$, $\{1\}$ (for even $m$), or $\{j\ge m+2\}$ is either adjacent to both
members of a given pair $P_i$ (namely $m$ to $P_{m-2}$, and $1$ to $P_2$) or
nonadjacent to both; hence compatibility between $I_{\rm spec}$ and $A$ depends
only on $(I_{\rm spec},A)$. Within $A$, nonconsecutive pairs $P_i,P_{i'}$
($|i-i'|\ge 4$) are mutually nonadjacent, whereas across two consecutive sweep
pairs $P_i=\{i,i+1\}$ and $P_{i+2}=\{i+2,i+3\}$ the unique commuting choice is
$(i,i+3)$ (distance~$3$, while the remaining three cross-distances lie in
$\{1,2\}$). Consequently, no independent set can visit three consecutive sweep
pairs $P_i,P_{i+2},P_{i+4}$ (which would require both $i+3$ and $i+2$ inside
$P_{i+2}$). For each admissible $(I_{\rm spec},A)$, summing over the allowed
vertex choices inside $A$ therefore factors the corresponding contribution to
$T_M(u;b)$ into a product of pairwise commuting operators of three types:
unpaired spectator factors $(-u)b_s h_s$ ($s\in I_{\rm spec}$), free pair sums
$(-u)(b_j h_j + b_{j+1} h_{j+1})$ on isolated visited pairs $P_j$, and forced
two-letter products $(-u)^2 b_i b_{i+3} h_i h_{i+3}$ on consecutive visited
pairs $(P_i,P_{i+2})$.

Applying conjugation by $V$ factor by factor reproduces $T_M(u;b')$ termwise:
every present spectator $b_s h_s$ ($s\ne m+1$) is invariant under $V$; every
free pair sum maps to $b'_j h_j + b'_{j+1} h_{j+1}$ by the pair-by-pair
transformation~\eqref{eq:ffd_twoline} in the proof of
Theorem~\ref{thm:ffd_sweep}; and every forced word $h_i h_{i+3}$ commutes with
every gate $R_k$ of the sweep (by~\eqref{eq:ffd_four}, $h_k h_{k+1}$
anticommutes with both $h_i$ and $h_{i+3}$ for $k\in\{i,i+2\}$ and commutes
with both for all other sweep indices $k$), while its scalar weight is strictly
invariant by~\eqref{eq:ffd_angles}--\eqref{eq:ffd_update},
\begin{equation}\label{eq:ffd_cross_inv}
 b'_i b'_{i+3} = (-s_{i+2} b_i)\, r_{i+2} = b_i b_{i+3},
\end{equation}
including at a zero pivot $r_{i+2}=0$ (which forces $b_{i+3}=0$, making both
sides vanish). By multiplicativity of unitary conjugation,
$V\,T_M(u;b)\,V^\dagger = T_M(u;b')$ holds sweep by sweep, proving part~(i).

Iterating~\eqref{eq:ffd_TM_sweep} over all Stage~1 sweeps immediately yields
the operator covariance identity~\eqref{eq:ffd_TM_stages},
$U_1\,T_M(u;b)\,U_1^\dagger = T_{P_L}(u;\tilde b)$. Conjugating Fendley's
inversion identity~\eqref{eq:ffd_TM_id} by $U_1$ then gives
\[
 P_M(u^2;b)\,\id = U_1 T_M(u;b) T_M(-u;b) U_1^\dagger
 = T_{P_L}(u;\tilde b) T_{P_L}(-u;\tilde b) = P_{P_L}(u^2;\tilde b)\,\id,
\]
so $P_M(u^2;b) = P_{P_L}(u^2;\tilde b)$. Combining this equality
with~\eqref{eq:ffd_PM_roots} (or directly with the secular-determinant
identity~\eqref{eq:ffd_PM_detA}, since the nonzero eigenvalues of the
skew-symmetric coupling matrix $A$ of $H_{\rm path}$ are $\pm\ii e_k$) yields
the factorization~\eqref{eq:ffd_PM_path}, completing the proof of part~(ii).
\end{proof}

\section{Two-qubit and native-gate decompositions of \texorpdfstring{$R_i(\theta)$}{Ri(theta)}}\label{sec:ffd_phys_gates}

In Fendley's $(M+2)$-qubit spin representation~\eqref{eq:ffd_spin}, each
elementary gate of our circuit takes the three-qubit Pauli-rotation form
$R_i(\theta) = \exp(-\tfrac{\ii\theta}{2} Z_i Y_{i+2} X_{i+3})$
in~\eqref{eq:ffd_Rspin}, acting nontrivially on $\{i, i+2, i+3\}$ with qubit
$i+1$ idle in the middle. (In the $M$-qubit
representation~\eqref{eq:aux_rep}, the same decompositions apply to every bulk
gate $i\ge 3$ after shifting qubit labels by two, while the boundary gates
$R_1(\theta) = \exp(-\tfrac{\ii\theta}{2} Y_1 X_2)$ and (for $M\ge 3$)
$R_2(\theta) = \exp(-\tfrac{\ii\theta}{2} Y_2 X_3)$ are already single adjacent
two-qubit rotations.)

To decompose~\eqref{eq:ffd_Rspin} into elementary two-qubit operations, we
conjugate the diagonal three-qubit rotation
$\exp(-\tfrac{\ii\theta}{2} Z_i Z_{i+2} Z_{i+3})$ by the single-qubit Clifford
basis change $V_i = (S_{i+2} H_{i+2}) H_{i+3}$ (where $H$ is the Hadamard gate
and $S = \mathrm{diag}(1,\ii)$ is the phase gate), which maps
$Z_{i+2} \mapsto Y_{i+2}$ and $Z_{i+3} \mapsto X_{i+3}$ under
$V_i(\cdot)V_i^\dagger$ (so in circuit order, $V_i^\dagger$ is applied first
and $V_i$ last). Writing
$\mathrm{CNOT}_{a\to b}$ for the controlled-NOT gate with control $a$ and
target $b$ (which conjugates $Z_b \mapsto Z_a Z_b$ while fixing $Z_a$), the
simplest decomposition is obtained when non-local (long-range) two-qubit
gates are available:
\begin{equation}\label{eq:ffd_R_lr}
 R_i(\theta)
 = V_i\,\mathrm{CNOT}_{i\to i+2}\,
   \exp\!\left(-\frac{\ii\theta}{2}\, Z_{i+2} Z_{i+3}\right)\,
   \mathrm{CNOT}_{i\to i+2}\, V_i^\dagger ,
\end{equation}
using only three two-qubit gates (one long-range $\mathrm{CNOT}_{i\to i+2}$
before and after a single two-qubit $ZZ$ rotation on the adjacent pair
$(i+2, i+3)$). If one further compiles into a standard gate set of
$\mathrm{CNOT}$ gates plus single-qubit rotations, replacing the central $ZZ$
rotation by $\mathrm{CNOT}_{i+2\to i+3}\,\exp(-\tfrac{\ii\theta}{2} Z_{i+3})\,\mathrm{CNOT}_{i+2\to i+3}$
(or equivalently setting $W_i^{\rm lr} = \mathrm{CNOT}_{i\to i+3}\,\mathrm{CNOT}_{i+2\to i+3}$)
gives
\begin{equation}\label{eq:ffd_R_lrcnot}
 R_i(\theta)
 = V_i\, W_i^{\rm lr}\,\exp\!\left(-\frac{\ii\theta}{2}\, Z_{i+3}\right)\,
   (W_i^{\rm lr})^\dagger V_i^\dagger ,
\end{equation}
which requires \emph{four} $\mathrm{CNOT}$ gates and a single continuous
single-qubit $Z$-rotation.

Compiling~\eqref{eq:ffd_R_lr}--\eqref{eq:ffd_R_lrcnot} onto concrete hardware
depends on the platform's connectivity and native two-qubit interaction. On
architectures with non-local connectivity (such as trapped ions or
reconfigurable neutral-atom arrays),~\eqref{eq:ffd_R_lr}--\eqref{eq:ffd_R_lrcnot}
translate directly into native M\o lmer--S\o rensen ($XX$) or controlled-phase
($\mathrm{CZ}$) gates dressed by single-qubit rotations. On a one-dimensional
chain restricted to \emph{nearest-neighbour} interactions (such as linear
superconducting-qubit layouts), bridging across the idle qubit $i+1$ is
achieved by conjugating $\mathrm{CNOT}_{i+1\to i+2}$ with a single
$\mathrm{SWAP}_{i,i+1}$,
\begin{equation}\label{eq:ffd_R_nn}
 R_i(\theta)
 = V_i\,\mathrm{SWAP}_{i,i+1}\,\mathrm{CNOT}_{i+1\to i+2}\,
   \exp\!\left(-\frac{\ii\theta}{2}\, Z_{i+2} Z_{i+3}\right)\,
   \mathrm{CNOT}_{i+1\to i+2}\,\mathrm{SWAP}_{i,i+1}\, V_i^\dagger ,
\end{equation}
costing \emph{five} adjacent two-qubit gates. When compiling further to a
nearest-neighbour native $\mathrm{CNOT}$ (or $\mathrm{CZ}$) plus single-qubit
gate set, one avoids paying three $\mathrm{CNOT}$ gates for a full
$\mathrm{SWAP}$ by using the four-gate ladder
$W_i^{\rm nn} = \mathrm{CNOT}_{i+1\to i}\,\mathrm{CNOT}_{i\to i+1}\,\mathrm{CNOT}_{i+1\to i+2}\,\mathrm{CNOT}_{i+2\to i+3}$
(which maps $Z_{i+3}\mapsto Z_{i+2}Z_{i+3}\mapsto Z_{i+1}Z_{i+2}Z_{i+3}\mapsto Z_i Z_{i+1}Z_{i+2}Z_{i+3}\mapsto Z_i Z_{i+2}Z_{i+3}$),
yielding
$R_i(\theta) = V_i W_i^{\rm nn}\exp(-\tfrac{\ii\theta}{2} Z_{i+3})(W_i^{\rm nn})^\dagger V_i^\dagger$
in \emph{eight} adjacent $\mathrm{CNOT}$ gates and one single-qubit
$Z$-rotation. When these individual gate decompositions and the final Clifford
layer $\mathcal{C}$ of Section~\ref{sec:ffd_phys} are assembled into the full circuit
network, further cancellations and global simplifications may be possible
within a given spin representation; we do not pursue such
representation-dependent circuit optimization further here.

\section{Proof of the Stage 1 separation of variables}\label{sec:aux_proof}

In this appendix we prove Theorem~\ref{thm:aux_paths} by computing the action
of a single Stage~1 sweep $W_m$ on the root variables $x_j$ and the charges
$F_m, J_m$ defined in~\eqref{eq:aux_FJ}.

Fix a prefix length $m\ge 3$ and index the $d = \lceil m/2\rceil$ active roots
of the parity of $m$ by $k=1,\ldots,d$:
\begin{equation}\label{eq:aux_uv}
 d = \lceil m/2\rceil,\qquad i_k = m - 2(d-k),\qquad
 u_k = x_{i_k},\qquad \alpha_k = a_{i_k}\quad (1\le k\le d),
\end{equation}
and set $v_k = x_{i_k+1}$, $\beta_k = a_{i_k+1}$ for $1\le k < d$ (plus
$v_0 = x_1$, $\beta_0 = a_1$ when $m$ is even). The $u_k$ are mutually
anticommuting Majoranas, each gate $R_{i_k}(\theta) = \exp(\tfrac{\theta}{2} u_k u_{k+1})$
rotates $(u_k, u_{k+1})$ by $R_{i_k}(\theta)\,u_k\,R_{i_k}(\theta)^\dagger
= c u_k - s u_{k+1}$ and $R_{i_k}(\theta)\,u_{k+1}\,R_{i_k}(\theta)^\dagger
= s u_k + c u_{k+1}$ ($c=\cos\theta, s=\sin\theta$), and the re-indexed
right factor $C_k := u_k v_k u_{k+1} = x_{i_k} x_{i_k+1} x_{i_k+2}$
of~\eqref{eq:ffd_Ci} commutes with every gate in $W_m$.

Define the tail vectors and norms
\begin{equation}\label{eq:aux_tails}
 T_k^{\rm u} = \sum_{\ell=k}^d \alpha_\ell u_\ell,\qquad
 t_k^2 = \sum_{\ell=k}^d \alpha_\ell^2,\qquad
 \kappa_m = t_1,\qquad t_{d+1} = 0,\qquad t_0 = t_1 .
\end{equation}
Substituting $b_{i_k} = \alpha_k \beta_k$ and $b_{i_k+1} = \beta_k \alpha_{k+1}$
into~\eqref{eq:ffd_angles} gives by descending induction
$c_{i_k} = (-1)^{d-k}\alpha_k/t_k$ and $s_{i_k} = -t_{k+1}/t_k$. Composing the
descending rotations followed by the return quarter turns (which cyclically
shift $u_k\mapsto u_{k-1}$ for $k>1$ and $u_1\mapsto (-1)^{d-1}u_d$) gives the
$d\times d$ orthogonal matrix $Q$ representing $W_m$ on
$\mathrm{span}_{\mathbb{R}}\{u_1,\ldots,u_d\}$:
\begin{align}
 (Qw)_k &= \frac{t_{k+1}}{t_k} w_k
         - \frac{\alpha_k}{t_k t_{k+1}} \sum_{\ell=k+1}^d \alpha_\ell w_\ell
         &&(k < d), \label{eq:aux_Q}\\
 (Qw)_d &= \frac{1}{t_1}\sum_{\ell=1}^d \alpha_\ell w_\ell . \nonumber
\end{align}
Evaluating~\eqref{eq:aux_Q} on $w = (\alpha_1,\ldots,\alpha_d)^{\mathsf T}$
collapses $F_m = T_1^{\rm u}$ onto the right-endpoint root:
\begin{equation}\label{eq:aux_Fone}
 W_m F_m W_m^\dagger = Q T_1^{\rm u} = \kappa_m u_d = \kappa_m x_m .
\end{equation}
For the next sweep on prefix length $m-3$, transport the root weights on
positions up to $m-2$ by
\begin{equation}\label{eq:aux_aprime}
 \alpha'_k = \frac{\alpha_k}{t_k t_{k+1}} \quad (1\le k\le d-1),\qquad
 \beta'_k = \beta_k t_k t_{k+2}
 \quad (1\le k\le d-2,\ \text{and } k=0 \text{ for even } m\ge 4),
\end{equation}
which reproduce the updated couplings~\eqref{eq:ffd_update} for all $i\le m-3$
($\alpha'_k \beta'_k = b'_{i_k}$, $\beta'_k \alpha'_{k+1} = b'_{i_k+1}$, and
$\beta'_0 \alpha'_1 = b_1$).

\begin{lemma}[One sweep on the bilinear charge]\label{lem:aux_one}
Define $F'_{m-3}$ and $J'_{m-3}$ by~\eqref{eq:aux_FJ} using the primed
weights~\eqref{eq:aux_aprime}. For every $m\ge 3$ with positive couplings,
\begin{equation}\label{eq:aux_one}
 W_m J_m W_m^\dagger = J'_{m-3} + \frac{1}{\kappa_m}\, F'_{m-3}\, x_m ,
\end{equation}
where both primed sums vanish whenever $m-3 \le 0$.
\end{lemma}

\begin{proof}
Grouping $J_m$ by its first letter $v_k$ gives $\sum_k \beta_k v_k T_{k+2}^{\rm u}$,
where $k$ runs over the second set of indices in~\eqref{eq:aux_aprime}. We show
that
\begin{equation}\label{eq:aux_anchor}
 W_m\big(\beta_k v_k T_{k+2}^{\rm u}\big) W_m^\dagger
 = \sum_{1\le\ell<k} \alpha'_\ell \beta'_k u_\ell v_k
   + \frac{\beta'_k}{\kappa_m}\, v_k u_d .
\end{equation}
For $k\ge 1$, let $\wedge$ denote the antisymmetrized Clifford product on
$\mathrm{span}_{\mathbb{R}}\{u_1,\ldots,u_d\}$ (so distinct basis vectors in a
fixed order multiply ordinarily). Since $W_m$ acts orthogonally on the
$u$-space and commutes with $C_k$, it acts factorwise on wedge products of
$u$-vectors. Using $u_k u_{k+1} u_\ell C_k = v_k u_\ell$ ($\ell\ge k+2$), we
write $v_k T_{k+2}^{\rm u} = (u_k\wedge u_{k+1}\wedge T_k^{\rm u})\, C_k$.
Setting $Z_k^{\rm u} = u_d/\kappa_m - \sum_{1\le\ell<k}\alpha'_\ell u_\ell$,
substitution into~\eqref{eq:aux_Q} yields
\[
 Q T_k^{\rm u} = t_k^2 Z_k^{\rm u},\qquad
 Q u_k = \alpha_k Z_k^{\rm u} + \frac{t_{k+1}}{t_k} u_k,\qquad
 Q u_{k+1} = \alpha_{k+1} Z_k^{\rm u} - \alpha_{k+1} \alpha'_k u_k
              + \frac{t_{k+2}}{t_{k+1}} u_{k+1} .
\]
Repeated terms cancel in $(Q u_k)\wedge (Q u_{k+1})\wedge (Q T_k^{\rm u})$,
leaving $t_k t_{k+2}\,(u_k\wedge u_{k+1}\wedge Z_k^{\rm u})$. Multiplying on
the right by $C_k$ restores $t_k t_{k+2}\, v_k Z_k^{\rm u}$; commuting $u_\ell$
($\ell<k$, distance $\ge 3$) past $v_k$ flips the minus sign, and multiplying
by $\beta_k$ gives~\eqref{eq:aux_anchor}. At an even left endpoint $k=0$,
$h_1 = v_0 u_1$ is fixed by $W_m$ and
$v_0 T_2^{\rm u} = h_1(u_1\wedge T_1^{\rm u}) \mapsto t_2 v_0 u_d$, matching
\eqref{eq:aux_anchor} since $\beta'_0 = \beta_0 \kappa_m t_2$. Summing
\eqref{eq:aux_anchor} over all allowed $k$ yields~\eqref{eq:aux_one}.
\end{proof}

\begin{proof}[Proof of Theorem~\ref{thm:aux_paths}]
The form of $\widehat H$ follows from iterating Theorem~\ref{thm:ffd_sweep},
and every Stage~1 gate uses only $h_1,\ldots,h_{M-1}$, so it commutes with
$\chi = Z_M$. After sweep~$a$, every subsequent sweep uses only gates $R_i$
with $i\le m_a - 5$, whose two root factors $x_i, x_{i+2}$ both anticommute
with $x_{m_a}$; hence $\eta_a = x_{m_a}$ is fixed by all later sweeps.
Applying~\eqref{eq:aux_Fone} at step~$1$ gives $\widehat F = \kappa^{[1]}\eta_1$
(writing $\kappa^{[a]} = \kappa_{m_a}$ evaluated on the primed weights received
from sweep $a-1$, or the weight of the single remaining root if $m_S\le 2$),
and iterating Lemma~\ref{lem:aux_one} sends each split-off term
$F'_{m_a-3} x_{m_a}/\kappa^{[a]}$ at step $a+1$ to
$(\kappa^{[a+1]}/\kappa^{[a]})\eta_{a+1}\eta_a$, proving~\eqref{eq:aux_jointJ}.
Distinct indices $m_a$ differ by at least $3$, so~\eqref{eq:ffd_xlaw} gives
$\{\eta_a,\eta_b\} = 2\delta_{ab}\id$. By~\eqref{eq:aux_exceptions}, the
only generators anticommuting with $x_{m_a}$ are $h_{m_a-2}$ and $h_{m_a+1}$,
both deleted by Stage~1 whenever in range, so $[\eta_a, \bar p_j] = 0$ for all
$a,j$. Finally, $m_a\le M$ gives $[\eta_a, \chi] = 0$ by~\eqref{eq:aux_edge}.
\end{proof}

\end{document}